\documentclass{lmcs} 
\newif\ifcomments\commentstrue

\newif\iflong\longfalse

\newif\iftwocolumns\twocolumnsfalse

\keywords{Multiparty session types, deadlock-freedom, synchronizability, message-sequence-charts}

\usepackage{hyperref}

\usepackage{macros/macros}
\usepackage{macros/laetitia_macro}

\usepackage{thmtools} 
\usepackage{thm-restate}
\usepackage{wrapfig}

\begin{document}

\title{Realisability of Global Types beyond Peer-to-Peer: Monotonicity, Decidability}

\author[C.~Di Giusto]{Cinzia {Di Giusto}\lmcsorcid{0000-0003-1563-6581}}[a]

\author[E.~Lozes]{Etienne Lozes\lmcsorcid{0000-0001-8505-585X}}

 \author[P.~Urso]{Pascal Urso}

\address{Université Côte d’Azur, CNRS, I3S, France}	
\email{cinzia.di-giusto, etienne.lozes, pascal.urso@univ-cotedazr.fr}  

\begin{abstract}

%
%
%
%

Multiparty Session Types (MPST) provide a type-theoretic foundation for specifying and verifying communication protocols in distributed systems. MPST rely on the notion of global type which specifies the global behaviour and local types, which are the projections of the global behaviour onto each local participant. A central notion in MPST is realisability — whether local implementations derived from a global specification correctly realise the intended protocol under a given communication model. While realisability has been extensively studied under peer-to-peer semantics, it remains poorly understood in alternative communication models such as bag-based, causally ordered, or synchronous communications.

In this paper, we develop a unified framework for reasoning about realisability across a spectrum of communication models. We show that the communication model impacts the notion of realisability. 
We define scheduler-insensitive communication models, and we show that realisability is preserved while constraining the communication model to another one if the more constrained one is scheduler-insensitive. We therefore establish a hierarchy of realisability notions depending on the considered communication model.

We then turn to decidability and  show that, in any scheduler-insensitive communication model that contains synchronous communication, deadlock-free realisability reduces to realisability in the synchronous model. Using this reduction, we show that deadlock-free realisability is decidable for complementable global types, given together with a complement, in two settings: the bag model and the one-bounded communication models.
\end{abstract}

\maketitle

\tableofcontents


\section{Introduction}

The design and verification of communication protocols in concurrent and distributed systems is a central concern in programming languages. A prominent formalism is Multiparty Session Types (MPST)—a type-theoretic framework that enables specification and static verification of structured interactions among multiple communicating entities~\cite{DBLP:conf/concur/VasconcelosH93,HondaYC08,10.1145/2873052}. 
MPST  define a global communication protocol that can be projected into local types for each participant, ensuring communication safety and deadlock-freedom.

In this work, we focus on the realisability problem, a foundational question in the theory of session types,  that concerns the soundness of the projection mechanism:
the realisability problem asks whether the local types obtained by projecting a global communication specification can be safely used for restricting process interactions to the original global protocol. 
This problem is central to the goal of correct-by-construction protocol design, as it ensures that local implementations derived from a specification do not introduce communication mismatches, deadlocks, or unintended behaviours. In the literature on MPST, this challenge has appeared under various names, including implementability and projectability, reflecting different perspectives on the same core issue. In this work, we adopt the term realisability, following the terminology introduced by Alur et al.~\cite{DBLP:journals/tcs/AlurEY05}, to emphasise the connection with automata-theoretic approaches. 

The goal of this paper is to tackle the realisability problem for a generalised class of global types, where protocols are specified as sets of message sequence charts (MSCs) rather than as a single linearised control flow. These sets (in the style of Alur's work) are specified via MSC graphs (finite state automata over the alphabet of synchronous exchanges of messages). This representation naturally captures concurrency, and partial orderings of events—features common in real-world protocols.

Our main contribution is to make this framework parametric in the communication model, allowing us to reason uniformly across both synchronous and asynchronous settings, from the fully asynchronous model (bag), passing through FIFO models (peer-to-peer, mailbox), to the fully synchronous one.  
%

We start with an example to motivate our choices and results. As mentioned above, we adopt the view of global types as automata where transitions capture exchanges between participants. This automaton-based perspective supports precise reasoning about the evolution of protocol states, accommodating branching, concurrency, and synchronisation.
It is more general than the standard process-algebra approach as it admits: 1) mixed choice, 2) non sender-driven choice, 3) some form of parallel behaviour. 

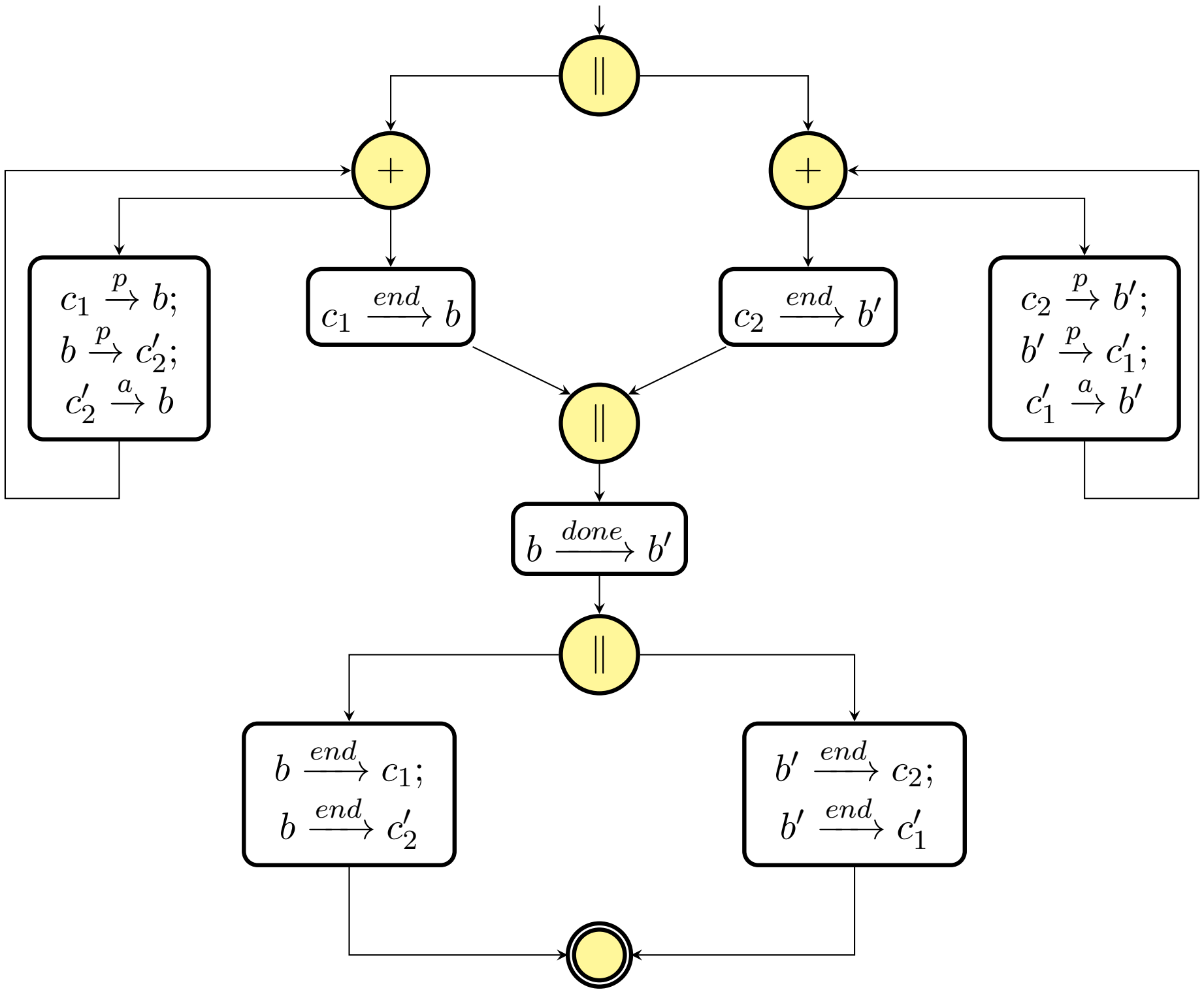
\begin{figure}
    \begin{tikzpicture}[>=stealth, node distance=2cm, auto]
  \node[noeud, initial above, initial text={}, initial distance=3mm, minimum size=1.5em] (q0) {$\|$};

  \node[noeud, minimum size=1.5em] (q1) [below left=1em and 4em of q0] {$+$};
  \node[bloc, minimum size=1.5em] (q3) [below left =1.5em and 4em of q1] {$\begin{array}{c}\gtlabel{c_1}{b}{p};\\\gtlabel{b}{c_2'}{p};\\\gtlabel{c_2'}{b}{a}\end{array}$};
  \node[bloc, minimum size=1.5em] (q4) [below =1.5em of q1] {$\gtlabel{c_1}{b}{end}$};

  \node[noeud, minimum size=1.5em] (q2) [below right=1em and 4em of q0] {$+$};
  \node[bloc, minimum size=1.5em] (q5) [below right =1.5em and 4em of q2] {$\begin{array}{c}\gtlabel{c_2}{b'}{p};\\\gtlabel{b'}{c_1'}{p};\\\gtlabel{c_1'}{b'}{a}\end{array}$};
  \node[bloc, minimum size=1.5em] (q6) [below =1.5em of q2] {$\gtlabel{c_2}{b'}{end}$};

  \node[noeud, minimum size=1.5em] (q7) [below=7em  of q0] {$\|$};
  \node[bloc, minimum size=1.5em] (qd) [below=1em of q7] {$\gtlabel{b}{b'}{done}$};
  \node[noeud, minimum size=1.5em] (qf) [below=1em of qd] {$\|$};
  \node[bloc, minimum size=1.5em] (q8a) [below left=1em and 3em of qf] {$\begin{array}{c}\gtlabel{b}{c_1}{end};\\\gtlabel{b}{c_2'}{end}\end{array}$};
  \node[bloc, minimum size=1.5em] (q8b) [below right=1em and 3em of qf] {$\begin{array}{c}\gtlabel{b'}{c_2}{end};\\\gtlabel{b'}{c_1'}{end}\end{array}$};
  \node[noeud, accepting, minimum size=1.5em] (q9) [below=6em of qf] {};

  \draw[->] (q0) -| (q1);
  \draw[->] (q0) -| (q2);

  \draw[->] (q1.south west) -| (q3.north);
  \draw[->] (q3.south) --++ (0,-1.5em) --++ (-3em,0) |- (q1.west);

  \draw[->] (q2.south east) -| (q5.north);
  \draw[->] (q5.south) --++ (0,-1.5em) --++ (3em,0) |-   (q2.east);

  \draw[->] (q1) -- (q4.north);
  \draw[->] (q4) -- (q7.north west);
  \draw[->] (q2) -- (q6.north);
  \draw[->] (q6) -- (q7.north east);
  \draw[->] (q7) -- (qd);
  \draw[->] (qd) -- (qf);
  \draw[->] (qf.west) -| (q8a.north);
  \draw[->] (qf.east) -| (q8b.north);
  \draw[->] (q8a) |- (q9);
  \draw[->] (q8b) |- (q9);
\end{tikzpicture}
    \caption{The MQTT global type, with publishing threads $c_i$ and subscribing threads $c_i'$.}\label{fig:mqtt-globaltype}
\end{figure}

\begin{figure}
    \begin{tikzpicture}[>=stealth, node distance=2cm, auto]

  \node[noeud, initial above, initial text={}, initial distance=3mm, minimum size=1.5em] (q0) {$\|$};

  \node[noeud, minimum size=1.5em] (q1) [below left=1em and 4em of q0] {$+$};
  \node[bloc, minimum size=1.5em] (q3) [below left =1.5em and 4em of q1] {$\begin{array}{c}\gtlabel{c_1}{b}{p};\\\gtlabel{b}{c_2}{p};\\\gtlabel{c_2}{b}{a}\end{array}$};
  \node[bloc, minimum size=1.5em] (q4) [below =1.5em of q1] {$\gtlabel{c_1}{b}{end}$};

  \node[bloc, minimum size=1.5em] (q6) [below =2.5em of q0] {$\gtlabel{c_2}{b'}{end}$};
            
  \node[noeud, minimum size=1.5em] (q7) [below=7em  of q0] {$\|$};
  \node[bloc, minimum size=1.5em] (q8) [below=.8em  of q7] {$\begin{array}{c}\gtlabel{b}{b'}{done};\\\gtlabel{b}{c_1}{end};\gtlabel{b'}{c_2}{end}\end{array}$};
  \node[noeud, accepting, minimum size=1.5em] (q9) [below=1.2em of q8] {};

  \draw[->] (q0) -| (q1);
  
  \draw[->] (q1.south west) -| (q3.north);
  \draw[->] (q3.south) --++ (0,-1.5em) --++ (-3em,0) |- (q1.west);

  
  \draw[->] (q1) -- (q4.north);
  \draw[->] (q4) -- (q7.north west);
  \draw[->] (q0) -- (q6.north);
  \draw[->] (q6) -- (q7.north);
  \draw[->] (q7) -- (q8.north);
  \draw[->] (q8) -- (q9);

    \begin{scope}[xshift=10em,yshift=-4em]
      \tikzstyle{every state}=[minimum size=1.5em,thick]
      \node[state,initial,initial text={}] (q00) at (0,0) {};
      \node[state] (q01) at (2,0) {};
      \node[state] (q10) at (0,-2) {};
      \node[state] (q11) at (2,-2) {};
      \node[state] (q20) at (0,-4) {};
      \node[state] (q21) at (2,-4) {};
      \node[state] (q30) at (0,2) {};
      \node[state] (q31) at (2,2) {};
      \node[state] (qd) at (4,2) {};
      \node[state,accepting] (q40) at (4,-2) {};
      \node[state] (q41) at (4,0) {};
      \draw[->] (q00) edge node[above,sloped] {$\gtlabel{c_1}{b}{p}$} (q10);
      \draw[->] (q00) edge node[above] {$\gtlabel{c_2}{b'}{end}$} (q01); 
      \draw[->] (q10) edge node[above,sloped] {$\gtlabel{c_2}{b'}{end}$} (q11);
      \draw[->] (q01) edge node[below,sloped] {$\gtlabel{c_1}{b}{p}$} (q11);
      \draw[->] (q10) edge node[above,sloped] {$\gtlabel{b}{c_2}{p}$} (q20);
      \draw[->] (q20) edge node[above,sloped] {$\gtlabel{c_2}{b'}{end}$} (q21);
      \draw[->] (q11) edge node[below,sloped] {$\gtlabel{b}{c_2}{p}$} (q21);
      \draw[->] (q30) edge node[above,sloped] {$\gtlabel{c_2}{b'}{end}$} (q31);
      \draw[->,bend left=20] (q20) edge node[above,sloped] {$\gtlabel{c_2}{b}{a}$} (q00);
      \draw[->,bend right=20] (q21) edge node[below,sloped] {$\gtlabel{c_2}{b}{a}$} (q01);
      \draw[->] (q31) edge node[above,sloped] {$\gtlabel{b}{b'}{done}$} (qd);
      \draw[->] (qd) edge node[above,sloped] {$\gtlabel{b}{c_1}{end}$} (q41);
      \draw[->] (q41) edge node[above,sloped] {$\gtlabel{b'}{c_2}{end}$} (q40);
      \draw[->] (q00) edge node[below,sloped] {$\gtlabel{c_1}{b}{end}$} (q30);
      \draw[->] (q01) edge node[above,sloped] {$\gtlabel{c_1}{b}{end}$} (q31);
    \end{scope}
\end{tikzpicture}
    \caption{A simplification of the MQTT global type, where only $c_1$ publishes, and its representation as an automaton.}\label{fig:mqtt-subtype}
\end{figure}
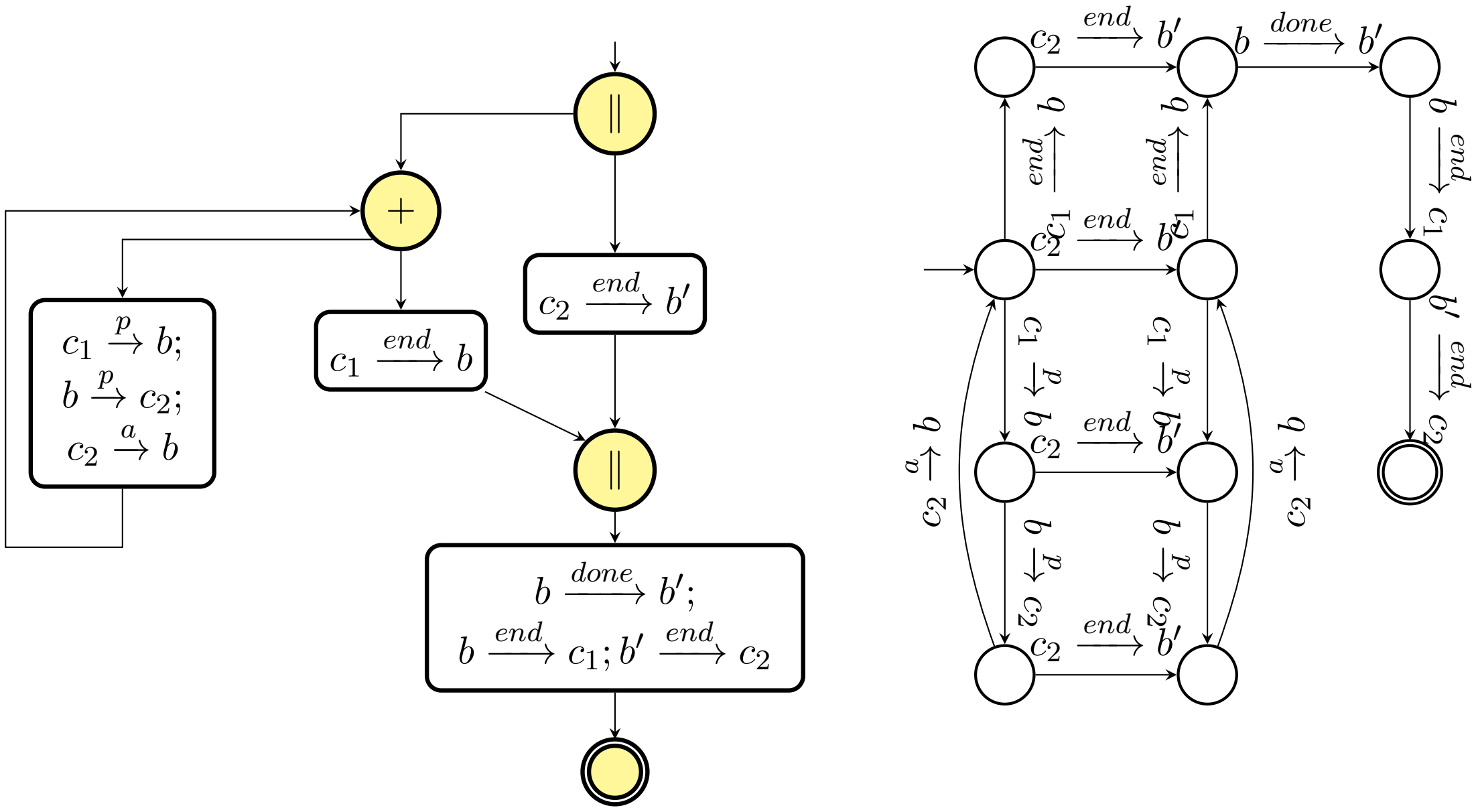

Take for instance a simplified variant of the MQTT publish/subscribe protocol. Two clients communicate through a multi-threaded broker; each client is itself made of a publishing thread ($c_1$ or $c_2$) and a subscribing thread ($c_1'$ or $c_2'$). 
Each client may independently send a publish ($p$) message to its corresponding broker thread ($b$ or $b'$), which forwards it to the subscribing thread of the other client, which itself responds with an acknowledgement ($a$). 
When a client has finished publishing, it sends an end message to the broker. 
When all clients have finished, the two broker threads synchronise (with a done message), the broker sends a final acknowledgement to all the threads of the clients, and the protocol terminates. 
Separating the publishing and subscribing threads of a client matters: with single-threaded clients, a client could send its end message while a publication of the other client is still in transit towards it, which would lead to a non-synchronisable interaction. 
This global behaviour is depicted in Figure \ref{fig:mqtt-globaltype}. We adopt a notation where nodes labelled with $\|$  represent thread creations and thread joins, whereas $+$ nodes represent choices or merge of distinct branches. A similar notation has been used in~\cite{DBLP:conf/popl/LangeTY15}. In most cases, we can compile this formalism to finite state automata. 
We illustrate the compilation to a finite state automaton in Figure~\ref{fig:mqtt-subtype} for a simplified version of the MQTT protocol where only $c_1$ publishes and clients are single-threaded (to keep the automaton readable).

Crucially, the choice of who sends first is not centralised---either client may initiate communication at any time, and the protocol loops accordingly. More precisely, the global type is not sender-driven, as for instance the initial state of the automaton in Figure~\ref{fig:mqtt-subtype} offers a choice between $\gtlabel{c_1}{b}{p}$ and $\gtlabel{c_2}{b'}{end}$. 
Despite not being sender-driven, this global type is realisable in our setting.

Letting several participants initiate communication independently is not specific to MQTT but a common pattern in real-world protocols. The WebSocket protocol, used by Internet clients for low-latency, full-duplex communication with a server, offers another illustration: once the initial HTTP Upgrade handshake completes, the connection becomes a persistent bidirectional byte stream, and either endpoint---client or server---may send a frame at any moment. The concurrency is here even stronger than in MQTT, as messages may cross in flight and neither side knows in advance who will speak next.

\subsection{Beyond P2P Semantics: the Need for General Communication Models}
Historically,  research on asynchronous MPST has predominantly focused on peer-to-peer communications. However, in practice, many systems are built on top of different communication models, such as unordered (or bag-based), mailbox-based, causally ordered, or bus-based communications. Moreover, as mentioned above, the question of implementability has been generally confined to adding some constraints on the syntax of global types (e.g., sender-driven choice that admits only non-mixed choice where sends are performed from the same participant). Such constraints respond to general properties that may seem arbitrary and loosely connected to the two guarantees mentioned above: session conformance and deadlock-freedom. 

In this paper, we have a two-fold objective; we aim at:
\begin{enumerate}
\item introducing a theory that is parametric in the communication model,
\item weakening the constraints on global types that guarantee realisability.  
\end{enumerate}

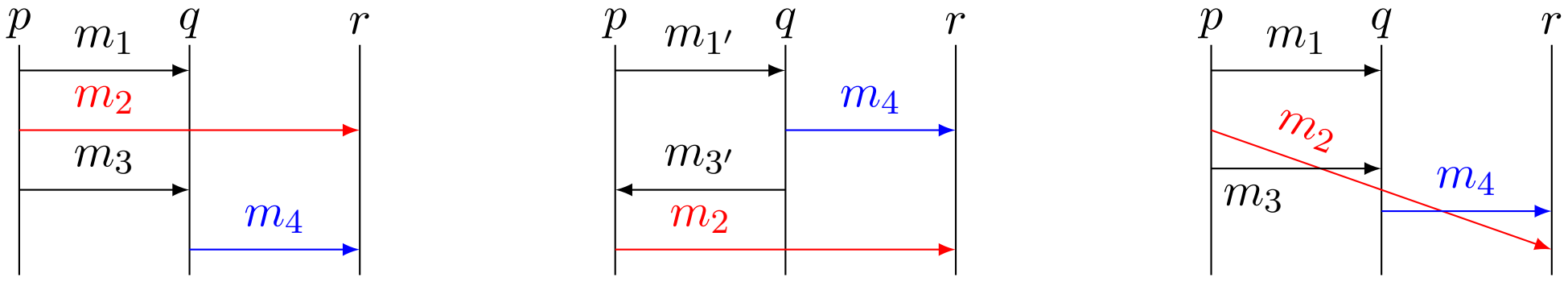
\begin{figure}
    \begin{tikzpicture}[scale=0.7]
        \begin{scope}
            \newproc{0}{p}{-2.7};
            \newproc{2}{q}{-2.7};
            \newproc{4}{r}{-2.7};

            \newmsgm{0}{2}{-0.3}{-0.3}{1}{0.5}{black};
            \newmsgm{0}{4}{-1.0}{-1.0}{2}{0.25}{red};
            \newmsgm{0}{2}{-1.7}{-1.7}{3}{0.5}{black};
            \newmsgm{2}{4}{-2.4}{-2.4}{4}{0.5}{blue};
        \end{scope}

        \begin{scope}[xshift=7cm]
            \newproc{0}{p}{-2.7};
            \newproc{2}{q}{-2.7};
            \newproc{4}{r}{-2.7};

            \newmsgm{0}{2}{-0.3}{-0.3}{1'}{0.5}{black};
            \newmsgm{2}{4}{-1.0}{-1.0}{4}{0.5}{blue};
            \newmsgm{2}{0}{-1.7}{-1.7}{3'}{0.5}{black};
            \newmsgm{0}{4}{-2.4}{-2.4}{2}{0.25}{red};
        \end{scope}

        \begin{scope}[xshift=14cm]
            \newproc{0}{p}{-2.7};
            \newproc{2}{q}{-2.7};
            \newproc{4}{r}{-2.7};

            \newmsgm{0}{2}{-0.3}{-0.3}{1}{0.5}{black};
            \newmsgm{0}{4}{-1.0}{-2.4}{2}{0.25}{red};
            \draw[>=latex,->] (0,-1.45) -- node [below, pos = 0.25] {$\msg_{3}$} (2,-1.45);
            \newmsgm{2}{4}{-1.95}{-1.95}{4}{0.5}{blue};
        \end{scope}

    \end{tikzpicture}
    \caption{The two interactions specified by $\gt_2$, and another unspecified interaction that happens in the projected system in the p2p semantics}\label{fig:gt2}
\end{figure}

The communication models mentioned before form a hierarchy (see Figure \ref{fig:communication-models-hierarchy}) from more relaxed to more constrained communication models, either in terms
of executions~\cite{DBLP:conf/fm/ChevrouH0Q19}, or in terms of message sequence 
charts~\cite{DBLP:journals/pacmpl/GiustoFLL23}.
Several interesting properties turn out to be monotonic in the communication model in the following sense: if a property is satisfied in a communication model, then it is preserved for more relaxed (resp. more constrained) ones. 
This  is true, for instance, when checking for reachability of a configuration,
for unspecified receptions (the first message in a queue cannot be received by its
destination process), orphan messages (i.e., messages sent by a peer but never received), etc.
Unfortunately, deadlock-freedom, and therefore deadlock-free realisability, are not monotonic.
To better understand this, take the following  two examples. First, consider an example of a global type (in standard MPST syntax) that is realisable in the peer-to-peer model but not in the mailbox one:  $$\gt_1 = \gtlabel{p}{q}{\msg_1} ;\  \gtlabel{r}{q}{\msg_2} ;\  \mathsf{end}.$$
 This global type is realisable in the peer-to-peer model, 
because the projection $p\parallel q \parallel r= !\msg_1 \parallel ?\msg_1.?\msg_2\parallel !\msg_2$ is deadlock-free and session conformant. However, this global type is not realisable in the mailbox model, where all incoming messages of process $q$ are stored in a unique FIFO queue,
because $\msg_2$ could be sent and hence stored in the queue before $\msg_1$  and cause a deadlock.
Second, consider this example where the converse happens: 
$$ 
\begin{array}{lll}
\gt_2 & = & \gtlabel{p}{q}{\msg_1} ;\  \textcolor{red}{\gtlabel{p}{r}{\msg_2}} ;\  \gtlabel{p}{q}{\msg_3} 
        ;\  \textcolor{blue}{\gtlabel{q}{r}{\msg_4}} ;\ \mathsf{end} 
\\
& + & \gtlabel{p}{q}{\msg_1'} ;\  \textcolor{blue}{\gtlabel{q}{r}{\msg_4}} ;\  \gtlabel{q}{p}{\msg_3'} 
        ;\  \textcolor{red}{\gtlabel{p}{r}{\msg_2}} ;\ \mathsf{end}  
\end{array}
$$
This global type $\gt_2$ is depicted in Figure~\ref{fig:gt2}; it features two possible
scenarios, starting either with $\msg_1$ or $\msg_1'$ (depicted on the left). 
It is not realisable in the peer-to-peer model, because the projection 
$p\parallel q \parallel r$ also admits the interaction where  $p$ and $q$ follow the first scenario, but $r$ follows the second scenario, resulting in a non synchronisable interaction (also depicted in Figure~\ref{fig:gt2}). However, this global type is realisable in the mailbox model, because the messages sent to $r$ are stored in a unique FIFO queue, and their order in the queue is sufficient for $r$ not to confuse the two scenarios.
Moreover, this global type, as well as the previous one, is realisable in the synchronous communication model, where ambiguity is resolved by the message ordering.   

These two examples show that realisability is not monotonic,
and suggest that every new communication model should prompt the development of a new ad hoc theory of realisable global types, with its own syntactic conditions. 

\subsubsection*{Contributions.}
In this paper, we make the following contributions.
\begin{itemize}
    \item We define a notion of deadlock-free realisability of global types that is parametric in the communication model (Section~\ref{sec:realisability-definition}). Global types are given as automata over synchronous message exchanges (Section~\ref{sec:global_types}). Their semantics is a set of MSCs, so it does not depend on the communication model, while the behaviour of their projection does (Section~\ref{sec:projection}).
    \item We introduce scheduler-insensitive communication models (Definition~\ref{def:scheduler-insensitive-model}): in such a model, a deadlock is never caused by the order in which the scheduler executes the actions of a synchronous MSC. We show that the synchronous, causally ordered, peer-to-peer and bag models, as well as the bounded peer-to-peer models, are scheduler-insensitive, whereas the mailbox model is not (Section~\ref{sec:preliminaries}).
    \item As the examples above show, deadlock-free realisability is not monotonic in the communication model in general. However, it is preserved when the communication model is constrained to a scheduler-insensitive model that contains all synchronous executions (Theorem~\ref{thm:monotonicity-of-deadlock-free-realisability}). In particular, a global type that is realisable in such a model is also realisable in the synchronous model (Corollary~\ref{cor:realisability-in-com-implies-realisability-in-synch}). This yields a hierarchy of realisability notions, from the bag model, through the peer-to-peer and causally ordered models, down to the synchronous model (Corollary~\ref{cor:realisability-hierarchy} and Figure~\ref{fig:realisability-hierarchy}).
    \item Conversely, in a scheduler-insensitive model that contains all synchronous executions, we reduce deadlock-free realisability to deadlock-free realisability in the synchronous model plus three conditions on the projection (Theorem~\ref{thm:main-theorem-realisability}, Section~\ref{sec:reduction-to-synch}).
    \item We use this reduction to obtain decidability results for complementable global types, i.e., global types whose complement is given as another global type. In this case, deadlock-free realisability is decidable in the synchronous model (Proposition~\ref{prop:decidability-of-implementability-in-synch}), in the bag model (Theorem~\ref{thm:decidability-of-implementability-in-p2p}, Section~\ref{sec:decidability-bag}), and in the one-bounded peer-to-peer and bag models (Theorem~\ref{thm:decidability-of-realisability-in-bounded}, Section~\ref{sec:decidability-bounded}).
    \item The results of Sections~\ref{sec:realisability} and~\ref{sec:decidability-of-realisability} are mechanised in the Rocq proof assistant and made available through the Zenodo repository \cite{di_giusto_2026_24833786} (Appendix~\ref{app:mechanisation}).
\end{itemize}
Section~\ref{sec:concl} concludes with some final remarks and discusses related works.

	\section{Preliminaries}\label{sec:preliminaries}


\subsection{Automata\label{sec:automata-standards}}
We assume the standard notions of words $w\in\Sigma^*$ over a finite alphabet $\Sigma$, of 
deterministic finite automata (DFA) and nondeterministic finite automata (NFA);
while dealing with NFA, we assume that an NFA may have $\varepsilon$-transitions. 

A non-deterministic finite automaton (NFA) is a tuple $\A=(Q,\Sigma,\delta,q_0,F)$, where $Q$ is a finite set of states, $\Sigma$ is a finite alphabet, $\delta\subseteq Q\times(\Sigma\cup \{\varepsilon\})\times Q$ is the transition relation, $q_0\in Q$ is the initial state, and $F\subseteq Q$ is the set of accepting states. We write $\delta^*(s,w)$ to denote the set of states $s'$ that are reachable from $s$ following a path labelled with $w$. The language accepted by $\A$, denoted $\languageofnfa{\A}$, is the set of words $w\in\Sigma^*$ such that $\delta^*(q_0,w)\cap F\neq\emptyset$.


To every NFA $\A=(Q,\Sigma,\delta,q_0,F)$, one can associate a DFA $\detof{\A}\eqdef(Q',\Sigma,\delta',q_0',F')$ where $Q'=2^Q$, $q_0'=\delta^*(q_0,\varepsilon)$, $F'$ is the set of subsets of $Q$ that contain at least one accepting state, and $\delta'$ is defined such that for all $S\in Q'$ and $a\in\Sigma$, $\delta'(S,a)=\bigcup\{\delta^*(s,a)\mid s\in S\}$.




We write $\acceptcompletion{\mathcal A}{}$ for the NFA obtained from $\mathcal A$ by setting
all states as accepting states. 

\subsection{Executions}
We assume a finite set of \emph{processes}, sometimes also called participants, $\Procs=\{p,q,\ldots\}$, and a finite set of messages 
$\Msg=\{\msg,\ldots\}$.
We consider two kinds of actions:  \emph{send actions} that are  of the form 
$\send{p}{q}{\msg}$ and are executed by  process $p$  sending message  $\msg$ to  $q$;
 \emph{receive actions} that are of the form $\recv{p}{q}{\msg}$ and are executed by  $q$ receiving  $\msg$ from  $p$.
We write $\Act$ for the finite set $\Procs\times\Procs\times\{!,?\}\times\Msg$ of all actions, and $\Actp$ for the set of actions 
that can be executed by $p$ (i.e., $\send{p}{q}{\msg}$ or $\recv{q}{p}{\msg}$). 
We omit processes when they are clear from the context and simply write $!\msg$ or $?\msg$ for a send or receive action, respectively.

An \emph{event} $\event$ of a sequence of actions $w\in \Act^*$ is an index $i$ in $\{1,\ldots,\length{w}\}$;
$i$ is a send (resp. receive) event of $w$ if $w[i]$ is a send (resp. receive) action.
We write $\sendeventsof{w}$ (resp. $\receiveeventsof{w}$) for the set of send (resp. receive) events 
of $w$ and $\eventsof{w}=\sendeventsof{w}\cup\receiveeventsof{w}$ for the set of all events of $w$.
When all events are labelled with distinct actions, we identify an event with its action.

An execution is a sequence of actions where 
a receive action is always preceded by a unique corresponding send action, i.e., this corresponds to the intuition that no message can be received without having been sent.

\begin{defi}[Execution]
	An \emph{execution} over $\Procs$ and $\Msg$ is a pair $e=(w,\source)$ where $w\in\Act^*$  
	and $\source:\receiveeventsof{w}\to\sendeventsof{w}$ is an injective function from receive events to send events such that for all receive events $r$ labelled with $\recv{p}{q}{\msg}$, $\source(r)$ is labelled with $\send{p}{q}{\msg}$ and
	$\source(r)<r$.
\end{defi}

When all send actions of a sequence of actions $w$ are distinct, there is at most one execution 
$\execution$ such that $w$ is the sequence of actions of $\execution$, and we often identify $w$ with $\execution$
and let $\source$ be implicit. 

An execution $e_1=(w_1,\source_1)$ is a \emph{prefix} of an execution $e_2=(w_2,\source_2)$ if $w_1$ is a prefix of $w_2$ and 
$\source_1$ is the restriction of $\source_2$ to $\receiveeventsof{w_1}$.
For a set of executions $\mathcal{E}$, we write $\prefixclosureof{\mathcal{E}}$ 
for the set of all prefixes of the executions in $\mathcal{E}$. 
We say that an execution $e_2$ is a \emph{completion} of an execution $e_1$
if $e_1$ is a prefix of $e_2$. 
The \emph{projection} $\projofon{e}{p}$ of an execution $e$ on a process $p$ 
is the subsequence of actions in $\Actp$.  
A send event $s$ is \emph{matched} if there is a receive event $r$ such that $s=\source(r)$.
An execution $e$ is \emph{orphan-free} if $\source$ is surjective over the send events of $e$, i.e.,
all sent messages have been received.

\subsection{Message Sequence Charts}
While executions correspond to a total order view of the events occurring in a 
system, message sequence charts (MSCs) adopt a distributed, partial order view on the events.
For a tuple $\msc=(w_p)_{p\in\Procs}$, each $w_p\in\Actsp$ 
is a sequence of actions representing  the ones executed by process $p$ according to some total, locally observable, order.
We write $\eventsof{\msc}$  for the set $\{(p,i) \mid p \in \Procs \text{ and } 0 \leq i < \length{w_p}\}$.
The label $\actionof{\event}$ of the event $\event=(p,i)$ is the action $w_p[i]$. The event $\event$
is a send (resp. receive) event if it is labelled with a send (resp. receive) action.
We write $\sendeventsof{\msc}$ (resp. $\receiveeventsof{\msc}$) for the set of send (resp. receive) events of $\msc$; we also write $\messageof{\event}$ for the message sent or received at event $\event$, and 
$\processof{\event}$ for the process executing $\event$. Finally, we write 
$\verticalorderstrict{\event_1}{\event_2}$ if there is a process $p$ and $i<j$ such that
$\event_1=(p,i)$ and $\event_2=(p,j)$.

\begin{defi}[MSC]\label{def:msc}
	An {MSC} over $\Procs$ and $\Msg$ is a tuple $\msc = \big((w_p)_{p\in\Procs},\source\big)$
    where
    \begin{enumerate}
        \item for each process $p$, $w_p\in\Actsp$ is a finite sequence of actions;
        \item $\source: \receiveeventsof{\msc} \to \sendeventsof{\msc}$ is 
            an injective function from receive events to send events such that
			for all receive events $\event$ labelled with $\recv{p}{q}{\msg}$,
            $\source(\event)$ is labelled with $\send{p}{q}{\msg}$.
    \end{enumerate}
\end{defi}

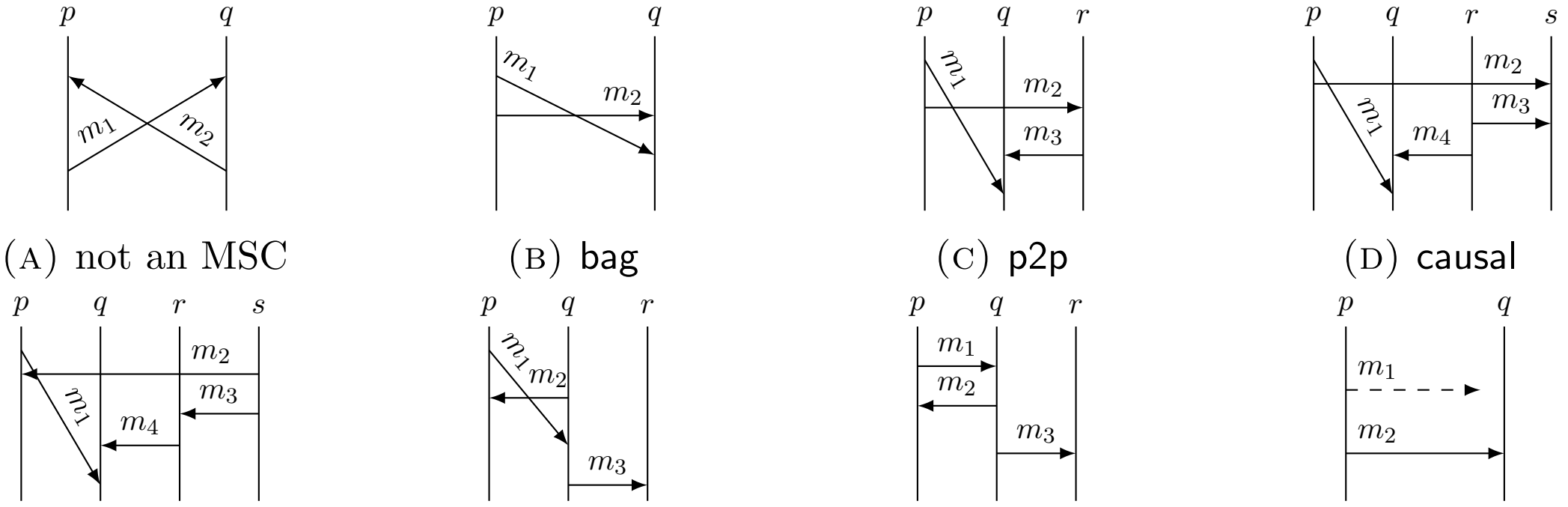
\begin{figure}[t]
			\captionsetup[subfigure]{justification=centering}
	\begin{subfigure}[t]{0.24\textwidth}\centering

		\begin{tikzpicture}[scale=0.7, every node/.style={transform shape}]
			\newproc{0}{p}{-2.2};
			\newproc{2}{q}{-2.2};

			\newmsgm{0}{2}{-1.7}{-0.5}{1}{0.25}{black};
			\newmsgm{2}{0}{-1.7}{-0.5}{2}{0.25}{black};

			\end{tikzpicture}
		\caption{not an MSC}	\label{fig:raw_msc_ex}

		\end{subfigure}
        \begin{subfigure}[t]{0.24\textwidth}\centering

            \begin{tikzpicture}[scale=0.7, every node/.style={transform shape}]
                \newproc{0}{p}{-2.2};
                \newproc{2}{q}{-2.2};
    
                \newmsgm{0}{2}{-0.5}{-1.5}{1}{0.1}{black};
                \newmsgm{0}{2}{-1}{-1}{2}{0.8}{black};
    
                \end{tikzpicture}
            \caption{$\bagmodel$}	\label{fig:bag_ex}
    
            \end{subfigure}
	\begin{subfigure}[t]{0.24\textwidth}\centering
		\begin{tikzpicture}[scale=0.7, every node/.style={transform shape}]
			\newproc{0}{p}{-2.2};
			\newproc{1}{q}{-2.2};
			\newproc{2}{r}{-2.2};

			\newmsgm{0}{1}{-0.3}{-2}{1}{0.15}{black};
			\newmsgm{0}{2}{-0.9}{-0.9}{2}{0.75}{black};
			\newmsgm{2}{1}{-1.5}{-1.5}{3}{0.5}{black};

		\end{tikzpicture}
		\caption{$\ppmodel$} \label{fig:pp_ex}
	\end{subfigure}
	\begin{subfigure}[t]{0.24\textwidth}\centering
		\begin{tikzpicture}[scale=0.7, every node/.style={transform shape}]
			\newproc{0}{p}{-2.2};
			\newproc{1}{q}{-2.2};
			\newproc{2}{r}{-2.2};
			\newproc{3}{s}{-2.2};
	
			\newmsgm{0}{3}{-0.6}{-0.6}{2}{0.8}{black};
			\newmsgm{2}{3}{-1.1}{-1.1}{3}{0.5}{black};
			\newmsgm{2}{1}{-1.5}{-1.5}{4}{0.5}{black};
			\newmsgm{0}{1}{-0.3}{-2}{1}{0.5}{black};
		\end{tikzpicture}
		\caption{$\causalmodel$} \label{fig:causal_ex}
	\end{subfigure}
\begin{subfigure}[t]{0.24\textwidth}\centering
	\begin{tikzpicture}[scale=0.7, every node/.style={transform shape}]
		\newproc{0}{p}{-2.2};
		\newproc{1}{q}{-2.2};
		\newproc{2}{r}{-2.2};
		\newproc{3}{s}{-2.2};

		\newmsgm{3}{0}{-0.6}{-0.6}{2}{0.2}{black};
		\newmsgm{3}{2}{-1.1}{-1.1}{3}{0.5}{black};
		\newmsgm{2}{1}{-1.5}{-1.5}{4}{0.5}{black};
		\newmsgm{0}{1}{-0.3}{-2}{1}{0.5}{black};
	\end{tikzpicture}
			\caption{$\mbmodel$} \label{fig:mb_ex}
\end{subfigure}
\begin{subfigure}[t]{0.24\textwidth}\centering
	\begin{tikzpicture}[scale=0.7, every node/.style={transform shape}]
		\newproc{0}{p}{-2.2};
		\newproc{1}{q}{-2.2};
		\newproc{2}{r}{-2.2};

		\newmsgm{0}{1}{-0.3}{-1.5}{1}{0.15}{black};
		\newmsgm{1}{0}{-0.9}{-0.9}{2}{0.25}{black};
		\newmsgm{1}{2}{-2}{-2}{3}{0.5}{black};
	\end{tikzpicture}
		\caption{$\busmodel$} \label{fig:bus_ex}
\end{subfigure}
\begin{subfigure}[t]{0.24\textwidth}\centering
	\begin{center}
		\begin{tikzpicture}[scale=0.7, every node/.style={transform shape}]
			\newproc{0}{p}{-2.2};
			\newproc{1}{q}{-2.2};
			\newproc{2}{r}{-2.2};

			\newmsgm{0}{1}{-0.5}{-0.5}{1}{0.5}{black};
			\newmsgm{1}{0}{-1}{-1}{2}{0.5}{black};
			\newmsgm{1}{2}{-1.6}{-1.6}{3}{0.5}{black};

		\end{tikzpicture}
		\caption{$\synchmodel$}
		\label{fig:rsc_ex}
	\end{center}
\end{subfigure}
\begin{subfigure}[t]{0.24\textwidth}\centering

	\begin{tikzpicture}[scale=0.7, every node/.style={transform shape}]
		\newproc{0}{p}{-2.2};
		\newproc{2}{q}{-2.2};

		\newmsgum{0}{2}{-0.8}{1}{0.2}{black};
		\newmsgm{0}{2}{-1.6}{-1.6}{2}{0.2}{black};

		\end{tikzpicture}
	\caption{an MSC with an orphan message}	\label{fig:orphan_ex}
\end{subfigure}
		\caption{Examples of MSCs for various communication models. The sender of a message is at the origin of the arrow and the receiver at the destination. Unmatched send events are depicted with dashed arrows.}\label{fig:exmscs}
\end{figure}

For an execution $\execution$,  $\mscof{\execution}$ is the MSC 
$\big((w_p)_{p\in\Procs},\source\big)$ where $w_p$ is the subsequence of $\execution$ restricted to the actions of $p$,
and $\source$ is the lifting of $\source_{\execution}$ to the events of $(w_p)_{p\in\Procs}$.

\begin{exa}
    \label{ex:msc}
     The MSC $\msc$ in Figure~\ref{fig:raw_msc_ex} is an MSC over $\Procs=\{p,q\}$ and $\Msg=\{\msg_1,\msg_2\}$
    with $\msc=\big((w_p,w_q),\source\big)$, $w_p = ?\msg_2!\msg_1$, $w_q = ?\msg_1!\msg_2$, $\source((p,0)) = (q,1)$,
    and $\source((q,0)) = (p,1)$. Note that there is no execution $\execution$ such that 
	$\msc=\mscof{\execution}$ as all receptions precede the corresponding sends. On the other hand, the MSC
	in Figure~\ref{fig:pp_ex} is $\mscof{\execution}$ for the execution $\execution$
	$=\big(!\msg_1!\msg_2?\msg_2!\msg_3?\msg_3?\msg_1,\source\big)$ where 
	$\source(3) = 2$, $\source(5) = 4$ and $\source(6) = 1$. It is the only execution that induces this MSC, but 
	in general there might exist several executions inducing the same MSC.
\end{exa}

For a set of processes $\Procs$, 
an MSC $M=\big((w_p)_{p\in\Procs},\source\big)$ is the \emph{prefix} 
of another MSC $M'=\big((w'_p)_{p\in\Procs},\source'\big)$, in short $M \prefixorder M'$,
if for all $p\in\Procs$, $w_p$ is a prefix of $w'_p$ and $\source'(e)=\source(e)$ for all receive events $e$ of $M$.
The \emph{concatenation} of MSCs $M_1$ and $M_2$ is the MSC  $M_1\cdot M_2$ 
obtained by gluing vertically  $M_1$ before $M_2$:
formally, if $M_1=((w_p^1)_{p\in\Procs},\source_1)$ and $M_2=((w_p^2)_{p\in\Procs},\source_2)$, 
then $M_1\cdot M_2=((w_p)_{p\in\Procs},\source)$ where
    for all $p$, $w_p=w_p^1\cdot w_p^2$, and
    $\source$ is defined by $\source(e) = \source_i(e)$ for all receive events $e$ of $M_i$ ($i=1,2$).

In a given MSC $M$,
an event $\event$ happens before  
 $\event'$, if 
(i) $\event$ and $\event'$ are events
of a same process $p$ and happen in that order on 
the time line of $p$,
or (ii) $\event$ is a send event matched by $\event'$,
or (iii) a sequence of such situations defines
a path from $\event$ to $\event'$.

\begin{defi}[Happens-before relation]
Let $M$ be an MSC. The happens-before relation over $M$
is the binary relation $\happensbeforestrict$ defined as 
the least transitive relation over $\eventsof{\msc}$ such that:
\begin{itemize}
   \item 
   for all 
   $p,i,j$, if $i<j$, then $(p,i)\happensbeforestrict (p,j)$, and
   \item 
   for all receive events $\event$, $\source(\event) \happensbeforestrict \event$.
\end{itemize}
\end{defi}

The link between executions and MSCs goes through the notion of linearisation: 
\begin{defi}[Linearisation]
	\label{def:linearisation}
	A \emph{linearisation} of an MSC $\msc$ is a
total order $\alinearisation$ on $\eventsof{\msc}$
	that refines $\happensbeforestrict$:  for all events $\event,\event'$, 
	if $\event\happensbeforestrict \event'$, then $\event\alinearisation \event'$. 
\end{defi}
We write $\linearisationsof{\msc}{}$ for the set of all linearisations of $\msc$.
We often identify a linearisation
with the execution it induces. 

\begin{exa}
	\label{ex:linearisation}
	Take the MSC $\msc_c$ in Figure~\ref{fig:rsc_ex}. 
	Its events are ordered by the happens-before relation: $!m_1 \happensbeforestrict ?m_1\happensbeforestrict!m_3$, and both $!m_3$ and $!m_2$
	happen before $?m_3$.
	Moreover, $\happensbeforestrict$ is a partial order, 
	and 
	$!m_1?m_1!m_2!m_3?m_3?m_2 \in \linearisationsof{\msc_c}{}$.
	On the other hand, consider the MSC $\msc'$ in Figure~\ref{fig:raw_msc_ex}; then
	$\happensbeforestrictof{\msc'}$ is not a partial order, because
	$?m_2\happensbeforestrictof{\msc'}!m_1\happensbeforestrictof{\msc'}?m_1\happensbeforestrictof{\msc'}!m_2\happensbeforestrictof{\msc'}?m_2$,
	therefore $\linearisationsof{\msc'}{}=\emptyset$.
\end{exa}

\subsection{Communication Models}
\begin{figure}
	\centering
	\begin{tikzpicture}

    \begin{scope}[xshift=0.5cm]
        \node[draw, ellipse, minimum width=10cm, minimum height=6cm, align=center] at (0,4.5) {};
        \node[draw, ellipse, minimum width=9cm, minimum height=5cm, align=center] at (0,4) {};
        \node[draw, ellipse, minimum width=8cm, minimum height=4cm, align=center] at (0,3.5) {};
        \node[draw, ellipse, minimum width=7cm, minimum height=3cm, align=center] at (0,3) {};
        \node[draw, ellipse, minimum width=5.5cm, minimum height=2cm, align=center] at (0,2.5) {};
        \node[draw, ellipse, minimum width=4cm, minimum height=1cm, align=center] at (0,2) {};
        \node at (0,7) {$\bagmodel$};
        \node at (0,6) {$\ppmodel$};
        \node at (0,5) {$\causalmodel$};
        \node at (0,4) {$\mbmodel$};
        \node at (0,3) {$\busmodel$};
        \node at (0,2) {$\synchmodel$};
    \end{scope}

    \begin{scope}[xshift=-0.5cm]
    \end{scope}

\end{tikzpicture}
	\caption{Hierarchy of communication models, both as sets of executions and as sets of MSCs.}\label{fig:communication-models-hierarchy}
\end{figure}
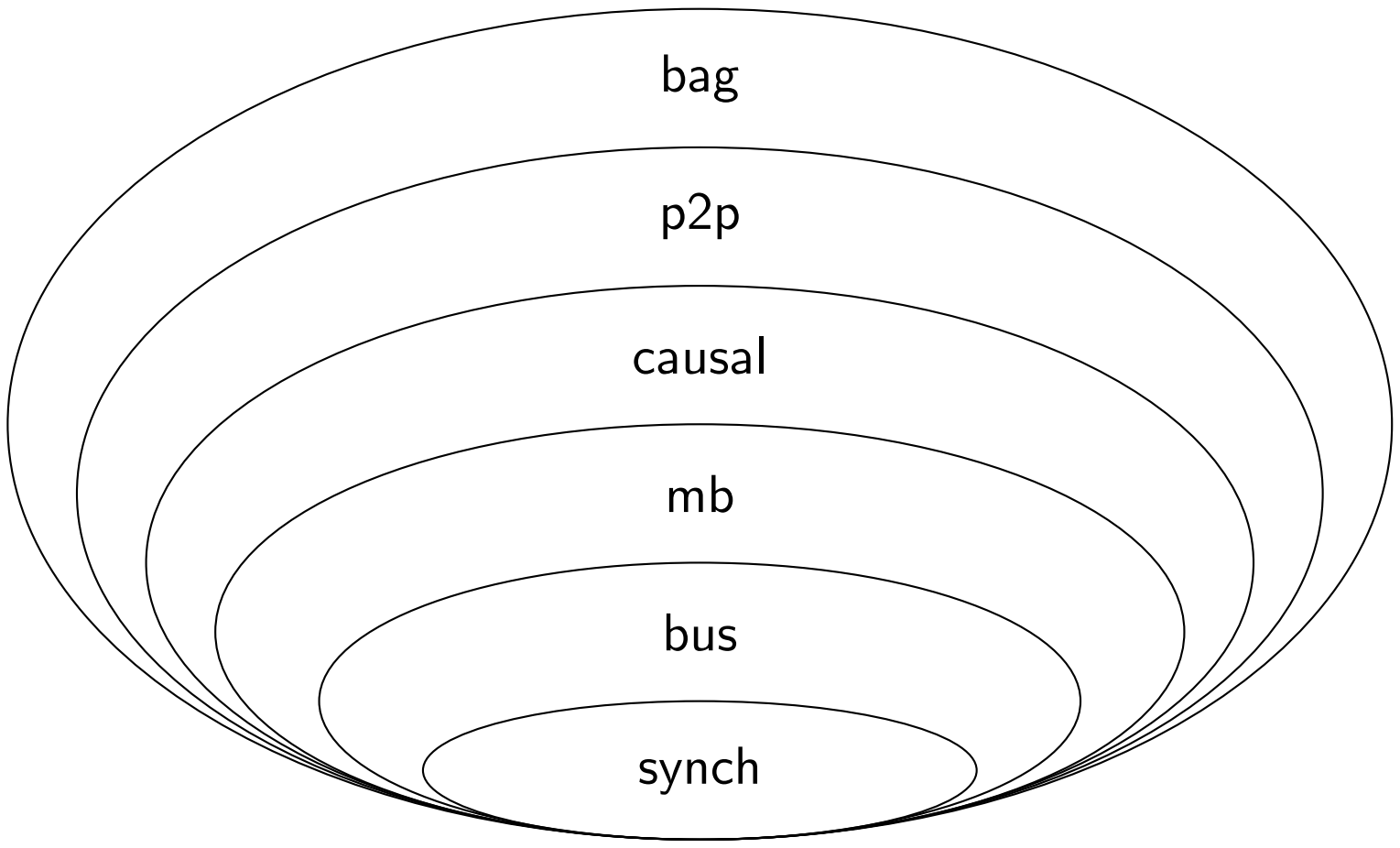

A communication model defines which executions conform to some rules. They are sometimes defined operationally, based on implementation of the transport layer (like queues). In this paper, we adopt a more denotational approach, and consider that a communication model is fully determined by the set of executions it allows. 

\begin{defi}[Communication model]
	\label{def:communication-model}
	A \emph{communication model} $\acommunicationmodel$ is a set 
	$\executionsofmodel{\acommunicationmodel}$ of executions.
\end{defi}


The simplest communication model is the \emph{bag communication model} ($\bagmodel$),
where all executions are allowed, i.e., any sent message can overtake another one, and no assumption holds on the order of message delivery. It represents the loosest degree of asynchrony.

\begin{defi}[$\bagmodel$]
	\label{def:bag-communication-model}
	$\executionsofmodel{\bagmodel}$ is the set of all executions.
\end{defi}

On the other side of the spectrum, in the synchronous communication model ($\synchmodel$), message exchanges can be thought of as rendez-vous synchronisations.
In other words, an execution $e$ belongs to $\executionsofmodel{\synchmodel}$ if
all send events are immediately followed by their corresponding receive events.

\begin{defi}[$\synchmodel$]
	An execution $\execution=(w,\source) \in \executionsofmodel{\synchmodel}$ if
	for all send events $s\in\sendeventsof{e}$, $s+1$ is a receive event of $e$ and $\source(s+1)=s$.
\end{defi}

Between these two extremes, we can find a number of communication models, with increased levels of synchrony. In the peer-to-peer communication model ($\ppmodel$), messages sent by a process $p$ to $q$ transit over a FIFO channel
that is specific to the pair $(p,q)$: if $p$ sends first $m_1$ then $m_2$ to $q$, 
then $m_2$ cannot overtake $m_1$ in the FIFO channel. In particular:
\begin{itemize}
	\item if $m_1$ is not received, then $m_2$ is not received either;
	\item if both are received, then $m_1$ is received before $m_2$.
\end{itemize}
      
\begin{defi}[$\ppmodel$]\label{def:p2p-communication-model}
	$\executionsofmodel{\ppmodel}$  is
	the set of executions $e$ such that for any two send events $s_1=\send{p}{q}{\msg_1}$ and 
	$s_2=\send{p}{q}{\msg_2}$ in $\sendeventsof{e}$, 
	with $s_1 < s_2$,
	one of the two holds:
	\begin{itemize}
		\item $s_2$ is unmatched, or
		\item there exist $r_1,r_2$ such that $r_1<r_2$, $\source(r_1)=s_1$, and $\source(r_2)=s_2$.
	\end{itemize}
\end{defi}

The causal communication model ($\causalmodel$) was introduced by Lamport~\cite{lamport1978time}; unlike other communication models, it is easier to define it denotationally rather than operationally\footnote{the possible implementations of this communication model, based on logical clocks, would lead us far from the scope of this work, see e.g.~\cite{kshemkalyani2011distributed}, Chapter~3.}. Intuitively, an execution is causal (or causally ordered) if a message sent to a process $p$ cannot overtake another message sent to the same process $p$ \emph{causally before}, even if the senders are different. 

\begin{defi}[$\causalmodel$]\label{def:causal-model}
	$\executionsofmodel{\causalmodel}$ is the set
	of executions $e$, with $M=\mscof{e}$, such that for any two send events $s_1=\send{p}{q}{\msg_1}$ and $s_2=\send{p'}{q'}{\msg_2}$ in $\sendeventsof{e}$, if
	$s_1 \porderstrictof{M} s_2$ and $q=q'$, then one of the two holds:
	\begin{itemize}
		\item $s_2$ is unmatched, or
		\item there exist $r_1,r_2$ such that $r_1 \porderstrictof{M} r_2$, $\source(r_1)=s_1$, and $\source(r_2)=s_2$.	
	\end{itemize}
\end{defi}

We end with the communication models based on a \emph{communication architecture} composed of FIFO queues, like the \emph{bus communication model} (a single FIFO queue merging all messages), the \emph{mailbox communication model} (a FIFO queue per process merging all incoming messages), and bounded variants of these models (the FIFO queues are often bounded), etc., and as a particular case, the $\ppmodel$ we already defined.

A communication architecture is a tuple $\big\{(Q_1,c_1),\ldots,(Q_n,c_n)\big\}$ such that $\Procs\times\Procs = Q_1\uplus\ldots\uplus Q_n$ and $c_i\in\Nat\cup\{\omega\}$ for all $i=1,\ldots,n$. 
Intuitively, $Q_i$ is the set of pairs of processes $(p,q)$ such that all messages sent by $p$ to $q$ transit over the $i$th queue, and $c_i$ is the capacity of that queue.
We assume all queues are FIFO\footnote{Some authors mix FIFO queues and bag queues, see for instance~\cite{DBLP:conf/concur/ClementeHS14}. }.

\begin{defi}\label{def:queue-based-communication-model}
	The communication model associated with a communication architecture 
	$\big\{(Q_1,c_1),\ldots,(Q_n,c_n)\big\}$ is
	the set of executions $e$ such that the following two conditions hold
	\begin{enumerate}
		\item
			for any two send events $s_1=\send{p_1}{q_1}{\msg_1}$ and 
		$s_2=\send{p_2}{q_2}{\msg_2}$ in $\sendeventsof{e}$, 
		with $s_1 < s_2$,
		one of the three holds:
		\begin{itemize}
			\item for all $i$, $\{(p_1,q_1),(p_2,q_2)\}\not\subseteq Q_i$, or
			\item $s_2$ is unmatched, or
			\item there exist $r_1,r_2$ such that $r_1<r_2$, $\source(r_1)=s_1$, and $\source(r_2)=s_2$.
		\end{itemize}
		\item for all queues $Q_i$ with capacity $c_i$, for all $e'\in\prefixclosureof{e}$,
		$$
		\cardinalof{\{s\in\sendeventsof{e'}\mbox{ such that } s\mbox{ is unmatched in $e'$ and }(\mathsf{sender}(s),\mathsf{receiver}(s))\in Q_i\}}\leq c_i.
		$$
	\end{enumerate}
\end{defi}

We write $\ppmodel[k]$ to denote the model corresponding to $\ppmodel$ where each queue has capacity $k$.
Given an MSC $\msc$, we write 
$\linearisationsof{\msc}{\acommunicationmodel}$
to denote 
$\linearisationsof{\msc}{}\cap\executionsofmodel{\acommunicationmodel}$; 
the executions of $\linearisationsof{\msc}{\acommunicationmodel}$
are called the linearisations of $\msc$ 
in the communication model $\acommunicationmodel$. 	

\begin{defi}[$\acommunicationmodel$-linearisable MSC]
	\label{def:linearisable-msc}
	An MSC $\msc$ is \emph{linearisable} in a communication model $\acommunicationmodel$ if 
	$\linearisationsof{\msc}{\acommunicationmodel}\neq\emptyset$.
	We write $\mscsetofmodel{\acommunicationmodel}$ for the set of all MSCs linearisable in $\acommunicationmodel$.
\end{defi}

\begin{exa}
	\label{ex:msc-linearisable}
	The MSC $M_b$ in Figure~\ref{fig:pp_ex} is linearisable in $\ppmodel$.
	It admits only one linearisation, and $\linearisationsof{M_b}{\ppmodel}=
		\{!m_1!m_2?m_2!m_3?m_3?m_1\}
		$.
	However, $M_b$ is not linearisable in $\synchmodel$.
	Finally, $M_c$ in Figure~\ref{fig:rsc_ex} is linearisable in $\synchmodel$ with
	$$\linearisationsof{M_c}{\synchmodel}=
	\{!m_1?m_1!m_2?m_2!m_3?m_3\}.
	$$
\end{exa}

Figure~\ref{fig:communication-models-hierarchy} shows a simplified hierarchy of some of these communication models (see also~\cite{ENGELS2002253,DBLP:conf/fm/ChevrouH0Q19,DBLP:journals/pacmpl/GiustoFLL23}
for more refined hierarchies). Figure~\ref{fig:exmscs} exemplifies this hierarchy.
Every example from Figure~\ref{fig:bag_ex} to Figure~\ref{fig:bus_ex} 
is in the corresponding communication model, but is also a counter-example for the next 
one in the hierarchy.

\begin{rem}
In Figure~\ref{fig:communication-models-hierarchy},
when we draw $\acommunicationmodel$ as included in $\acommunicationmodel'$, we mean that $\executionsofmodel{\acommunicationmodel}\subseteq \executionsofmodel{\acommunicationmodel'}$. Note that it also implies that 
$\mscsetofmodel{\acommunicationmodel}\subseteq\mscsetofmodel{\acommunicationmodel'}$. However, the converse does not necessarily hold, and we could have $\mscsetofmodel{\acommunicationmodel}\subseteq\mscsetofmodel{\acommunicationmodel'}$ but
$\executionsofmodel{\acommunicationmodel}\not\subseteq \executionsofmodel{\acommunicationmodel'}$. Although it does not happen with the communication models we consider in this paper, this happens with the $1$-$n$ (or \emph{senderbox}) communication model, which is incomparable with $\mbmodel$
in terms of executions, but included in $\mbmodel$ in terms of MSCs (see~\cite{DBLP:conf/fm/ChevrouH0Q19} and~\cite{DBLP:journals/pacmpl/GiustoFLL23} for details).
\end{rem}

\subsection{Communicating finite state machines}
Communicating finite state machines~\cite{BrandZafiropulo} are non-deterministic finite state automata (NFA), possibly with $\varepsilon$-transitions, 
where the alphabet is the set of actions that can be executed by the processes.

\begin{defi}[CFSM] 
    A communicating finite state machine (CFSM) is an NFA with $\varepsilon$-transitions $\acfsm$ over the alphabet $\Act$.
    A system of CFSMs is a tuple $\cfsms = (\acfsm_p)_{p\in\Procs}$.
\end{defi}

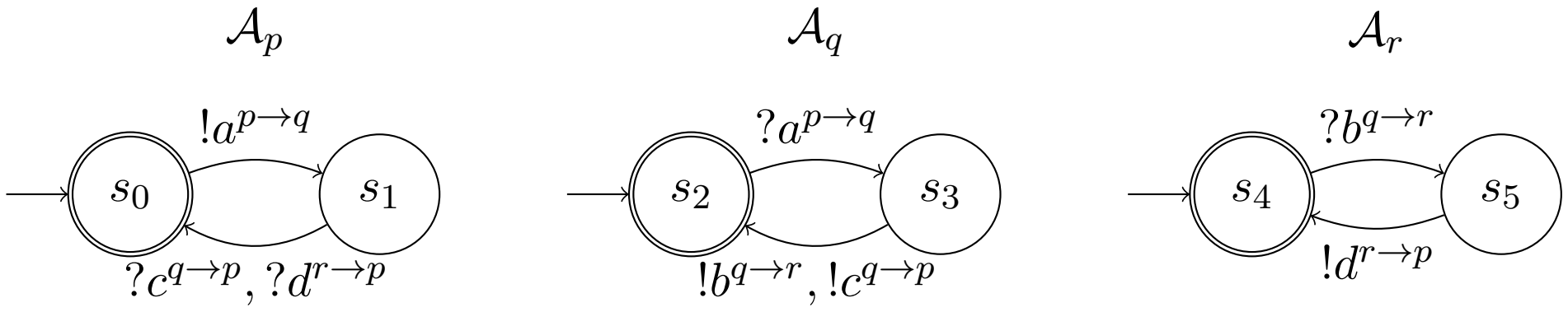
\begin{figure}
	\centering
	\begin{tikzpicture}
    \begin{scope}[xshift=-4.5cm]
        \node[state, initial, initial text={}, accepting] (q0) at (0,0) {$s_0$};
        \node[state] (q1) at (2,0) {$s_1$};
        \node at (1,1.3) {$\acfsm_p$};
        \draw[->, bend left=20] (q0) edge node[above] {$\send{p}{q}{a}$} (q1);
        \draw[->, bend left=30] (q1) edge node[below] {$\recv{q}{p}{c},\recv{r}{p}{d}$} (q0);
    \end{scope}
    \begin{scope}
        \node[state, initial, initial text={}, accepting] (r0) at (0,0) {$s_2$};
        \node[state] (r1) at (2,0) {$s_3$};
        \node at (1,1.3) {$\acfsm_q$};
        \draw[->, bend left=20] (r0) edge node[above] {$\recv{p}{q}{a}$} (r1);
        \draw[->, bend left=30] (r1) edge node[below] {$\send{q}{r}{b}, \send{q}{p}{c}$} (r0);
    \end{scope}
    \begin{scope}[xshift=4.5cm]
        \node[state, initial, initial text={}, accepting] (s0) at (0,0) {$s_4$};
        \node[state] (s1) at (2,0) {$s_5$};
        \node at (1,1.3) {$\acfsm_r$};
        \draw[->, bend left=20] (s0) edge node[above] {$\recv{q}{r}{b}$} (s1);
        \draw[->, bend left=20] (s1) edge node[below] {$\send{r}{p}{d}$} (s0);
    \end{scope}
\end{tikzpicture}
	\caption{A system of CFSMs with three processes.}\label{fig:cfsm_ex}
\end{figure}

\begin{exa}
	\label{ex:cfsm}
	Figure~\ref{fig:cfsm_ex} depicts a system $(\acfsm_p,\acfsm_q,\acfsm_r)$ with three processes $p,q,r$. 
\end{exa}

Given a system of CFSMs $\cfsms=(\acfsm_p)_{p\in\Procs}$,
we write $\acceptcompletion{\cfsms}{}$ for the system of CFSMs $\acceptcompletion{\cfsms}=(\acceptcompletion{\acfsm_p})_{p\in\Procs}$
where all states are accepting.

\begin{defi}[Executions of a system of CFSMs in $\acommunicationmodel$]\label{def:executions-of-cfsms}
Given a system 
$\cfsms = (\acfsm_p)_{p\in\Procs}$ of CFSMs, and a communication model $\acommunicationmodel$,
 $\executionsofcfsms{\cfsms}{\acommunicationmodel}$ is the set  of \emph{executions} $e\in\executionsofmodel{\acommunicationmodel}$
such that for all $p$, $\projofon{e}{p}$ is in $\languageofnfa{\acfsm_p}{}$.
We write $\mscsofcfsms{\cfsms}{\acommunicationmodel}$ for the set $\{\mscof{e} \mid e\in\executionsofcfsms{\cfsms}{\acommunicationmodel}\}$.
\end{defi}

\begin{exa}
	\label{ex:executions-of-cfsms}
	Let $\cfsms=(\acfsm_p,\acfsm_q,\acfsm_r)$ be the system of CFSMs in Figure~\ref{fig:cfsm_ex}.
	Then: 
	$$\mscsofcfsms{\cfsms}{\acommunicationmodel} =
	\begin{tikzpicture}[baseline=2.4ex,scale=1]
		\draw[decorate,decoration={brace,amplitude=10pt},thick] (-0.5,-0.5) -- (-0.5,1.5);
		\begin{scope}
			\draw (0,0) -- (0,1) node [above] {$p$};
			\draw (1,0) -- (1,1) node [above] {$q$};
			\draw (2,0) -- (2,1) node [above] {$r$};
			\draw[->] (0,0.8) -- (1,0.8) node [midway, above] {$a$};
			\draw[->] (1,0.2) -- (0,0.2) node [midway, above] {$c$};
		\end{scope}
		\node at (3,0.5) {$,$};
		\begin{scope}[xshift=4cm]
			\draw (0,0) -- (0,1) node [above] {$p$};
			\draw (1,0) -- (1,1) node	 [above] {$q$};
			\draw (2,0) -- (2,1) node [above] {$r$};
			\draw[->] (0,0.8) -- (1,0.8) node [midway, above] {$a$};
			\draw[->] (1,0.5) -- (2,0.5) node [midway, above] {$b$};
			\draw[->] (2,0.2) -- (0,0.2) node [pos=0.8, above] {$d$};
		\end{scope}
		\draw[decorate,decoration={brace,amplitude=10pt,mirror},thick] (6.5,-0.5) -- (6.5,1.5);
		\node at (7,1.5) {$*$};
	\end{tikzpicture}
	$$
	and
	$
		\executionsofcfsms{\cfsms}{\acommunicationmodel} =
		(!a?a!c?c+!a?a!b?b!d?d)^*
	$
	provided $\executionsofmodel{\acommunicationmodel}\supseteq\executionsofmodel{\synchmodel}$.
\end{exa}

\begin{exa}
	\label{ex:executions-of-cfsms-2}
	Let $\cfsms=(\acfsm_p,\acfsm_q)$ be the system of CFSMs depicted below.

	\medskip
	
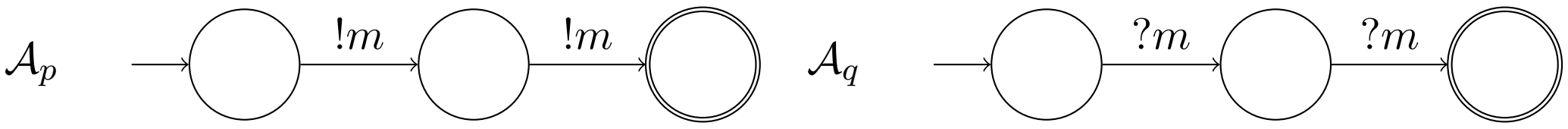
{
	\centering

	\begin{tikzpicture}
		\begin{scope}
		\node[state, initial, initial text={}] (p0) {};
		\node[state, right of=p0, xshift=1cm] (p1) {};
		\node[state, right of=p1, xshift=1cm, accepting] (p2) {};
		\draw[->] (p0) edge node[above] {$!m$} (p1);
		\draw[->] (p1) edge node[above] {$!m$} (p2);
		\node[left=1cm of p0] {$\acfsm_p$};
\end{scope}
\begin{scope}
		\node[state, initial, initial text={},right of=p2, xshift=2cm] (q0) {};
		\node[state, right of=q0, xshift=1cm] (q1) {};
		\node[state, right of=q1, xshift=1cm, accepting] (q2) {};
		\draw[->] (q0) edge node[above] {$?m$} (q1);
		\draw[->] (q1) edge node[above] {$?m$} (q2);
		\node[left=1cm of q0] {$\acfsm_q$};
			
\end{scope}

	\end{tikzpicture}
	}

	\medskip

	\noindent Then 
	$
	\mscsofcfsms{\cfsms}{\bagmodel} =
	
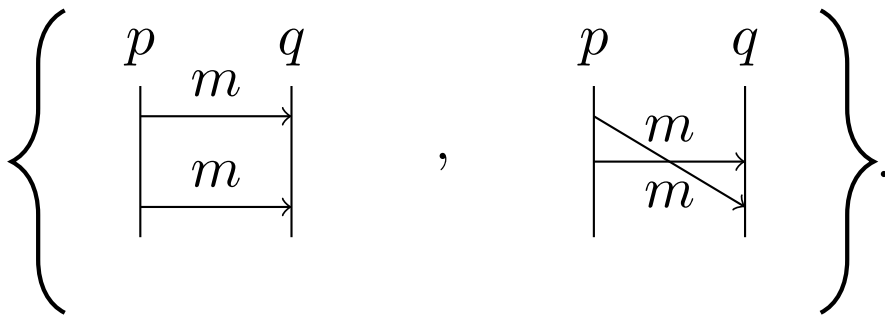
\begin{tikzpicture}[baseline=2.4ex,scale=1]
		\draw[decorate,decoration={brace,amplitude=10pt},thick] (-0.5,-0.5) -- (-0.5,1.5);
		\begin{scope}
			\draw (0,0) -- (0,1) node [above] {$p$};
			\draw (1,0) -- (1,1) node [above] {$q$};
			\draw[->] (0,0.8) -- (1,0.8) node [midway, above] {$m$};
			\draw[->] (0,0.2) -- (1,0.2) node [midway, above] {$m$};
		\end{scope}
		\node at (2, 0.5) {$,$};
		\begin{scope}[xshift=3cm]
			\draw (0,0) -- (0,1) node [above] {$p$};
			\draw (1,0) -- (1,1) node	 [above] {$q$};
			\draw[->] (0,0.8) -- (1,0.2) node [midway, above] {$m$};
			\draw[->] (0,0.5) -- (1,0.5) node [midway, below] {$m$};
		\end{scope}
		\draw[decorate,decoration={brace,amplitude=10pt,mirror},thick] (4.5,-0.5) -- (4.5,1.5);
	\end{tikzpicture}
	$.
	Note that the MSC on the right would not be in 
	$\mscsofcfsms{\cfsms}{\ppmodel}$. 
	Note also that this MSC only admits one linearisation, which is the execution
	$(w,\source)$ where
	$w = !m!m?m?m$,
	$\source(3) = 2$, and $\source(4) = 1$. Without specifying the source function,
	the execution could be confused with a linearisation of the MSC on the left.
\end{exa}

\begin{rem}
	Assume $\acommunicationmodel$ is a communication model, 
	$\cfsms$  a system of CFSMs, and $e,e'\in\executionsofmodel{\acommunicationmodel}$ such that $\mscof{e}=\mscof{e'}$.
	Then $e\in\executionsof{\cfsms}{\acommunicationmodel}$ 
	if and only if $e'\in\executionsof{\cfsms}{\acommunicationmodel}$. This follows from the fact that $\projofon{e}{p}= \projofon{e'}{p}$ for all $p$.
\end{rem}

\subsection{Orphan-freedom and deadlock-freedom}

A system is orphan-free if, whenever all machines have reached an accepting state, no message
remains in transit, i.e., no message is sent but not received. All  synchronous executions are orphan-free by definition.

\begin{defi}[Orphan-free]\label{def:orphan-free}
	A system of CFSMs $\cfsms$ is \emph{orphan-free} for a communication model 
	$\acommunicationmodel$ if
	for all $e\in\executionsofcfsms{\cfsms}{\acommunicationmodel}$,
	$e$ is orphan-free.
\end{defi}

A system is deadlock-free if  
any \emph{partial} execution can be completed to an accepting execution.

\begin{defi}[Deadlock-free]\label{def:deadlock-free}
	A system of CFSMs $\cfsms$ is \emph{deadlock-free} for a communication model
	$\acommunicationmodel$ if for all 
	$e\in\executionsofcfsms{\acceptcompletion{\cfsms}}{\acommunicationmodel}$,
	there is an execution $e'\in\executionsofcfsms{\cfsms}{\acommunicationmodel}$ 
	such that $e\prefixorder e'$.
\end{defi}

\begin{exa}
	Consider the system of CFSMs $\cfsms=(\acfsm_p,\acfsm_q)$ depicted below.

	\medskip

	
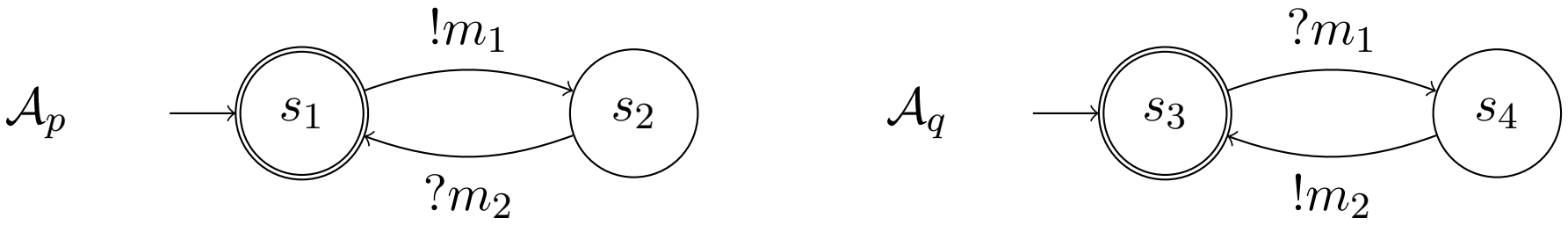
{\centering
	\begin{tikzpicture}
		\begin{scope}	
		\node (pl) at (-2,0) {$\acfsm_p$};
		\node[state, initial, initial text={}, accepting] (a0) {$s_1$};
		\node[state, right of=a0, xshift=1.5cm] (a1) {$s_2$};
		\draw[->] (a0) edge[bend left=20] node[above] {$!m_1$} (a1);
		\draw[->] (a1) edge[bend left=20] node[below] {$?m_2$} (a0);
		\end{scope}
		\begin{scope}
		\node[state, initial, initial text={}, accepting, right of=a1, xshift=3cm] (b0) {$s_3$};
		\node[left=1cm of b0] (ql) {$\acfsm_q$};
		\node[state, right of=b0, xshift=1.5cm] (b1) {$s_4$};
		\draw[->] (b0) edge[bend left=20] node[above] {$?m_1$} (b1);
		\draw[->] (b1) edge[bend left=20] node[below] {$!m_2$} (b0);
		\end{scope}
		
	\end{tikzpicture}}

	\medskip

	Then the system is deadlock-free and orphan-free in $\ppmodel$.
	However, if we assume that $s_2$ also is an accepting state in $\acfsm_p$,
	then the system is no longer orphan-free in $\ppmodel$ (for instance,
	$!m_1$ is an accepting execution that contains an orphan message).
	In contrast, if $\acfsm_p$ had no accepting state, then the system would
	no longer be deadlock-free (whatever the communication model), because
	we would have 
	$\executionsofcfsms{\acceptcompletion{\cfsms}}{\acommunicationmodel} \neq \emptyset$ 
	and
	$\executionsofcfsms{\cfsms}{\acommunicationmodel} = \emptyset$.
\end{exa}

\begin{rem}\label{rem:equivalent-formulation-of-deadlock-free-cfsms}
	A system of CFSMs $\cfsms$ is \emph{deadlock-free} for 
	$\acommunicationmodel$ if and only if 
	$$
	\executionsofcfsms{\acceptcompletion{\cfsms}}{\acommunicationmodel}\subseteq
	\prefixclosureof{\executionsofcfsms{\cfsms}{\acommunicationmodel}}
	$$
\end{rem}

\subsection{Properties of communication models}


In this section we introduce scheduler-insensitivity, a property of communication models that
leverages monotonic reasoning on deadlock-freedom in the context of systems typed 
by session types. Intuitively, a communication model is scheduler-insensitive if 
any partial execution coming from a synchronous MSC can be extended to a 
complete execution of the same synchronous MSC while remaining in the communication model.
Our main result in this section is that all communications models we considered,
but the $\mbmodel$ and $\busmodel$, are scheduler-insensitive.
For some communication models, this property is a direct consequence of the 
fact that they are scheduler-invariant 
(see Definition~\ref{def:scheduler-invariant-communication-model},
a stronger property than scheduler-insensitivity.

We first introduce scheduler-insensitivity and scheduler-invariance, and then we show that all communication models we considered, but the $\mbmodel$ and $\busmodel$, are scheduler-insensitive.

\subsubsection{Scheduler-insensitive communication models}

The intuition behind this property is the following: if there is a deadlock, then it is not due to the scheduler. 

Let $M$ be an MSC, and $\acommunicationmodel$ a communication model; a partial linearisation of $M$ is an execution $e\in\linearisationsof{\prefixclosureof{M}}{\acommunicationmodel}$.
We say that $e$ is a deadlock of $M$ in $\acommunicationmodel$ if for all actions $a$ such that $e\cdot a\in\linearisationsof{M}{}$, $e\cdot a \not\in\executionsofmodel{\acommunicationmodel}$. In other words, $e$ is a deadlock of $M$ in $\acommunicationmodel$ if it is the beginning of a scheduling of $M$ that ``gets stuck'' on each process that did not yet execute all its actions in $M$ ``because of the communication model $\acommunicationmodel$''.

A communication model $\acommunicationmodel$ is scheduler-insensitive if no partial linearisation of a synchronous MSC is a deadlock.

\begin{defi}[Scheduler-insensitive communication model]\label{def:scheduler-insensitive-model}
    A communication model $\acommunicationmodel$
    is \emph{scheduler-insensitive} if for all MSCs $M\in\mscsetofmodel{\synchmodel}$,
    $$
    \linearisationsof{\prefixclosureof{M}}{\acommunicationmodel} \subseteq
    \prefixclosureof{\linearisationsof{M}{\acommunicationmodel}}.
    $$ 
\end{defi}

\begin{exa}
    The $\mbmodel$ communication model is not scheduler-insensitive: consider a synchronous MSC $M=\mscof{\gtlabel{p_1}{q}{a}\cdot \gtlabel{p_2}{q}{b}}$. Then 
    $\send{p_2}{q}{b}\send{p_1}{q}{a}\in\linearisationsof{\prefixclosureof{M}}{\mbmodel}$,
    but there is no execution $e'\in\linearisationsof{M}{\mbmodel}$ such that $\send{p_2}{q}{b}\send{p_1}{q}{a}$ is a prefix of $e'$.
\end{exa}

In order to prove that some communication models are scheduler-insensitive, we first introduce the notion of scheduler-invariance, which, as we shall see, is a stronger property than scheduler-insensitivity.

\begin{defi}[Scheduler-invariant communication model]\label{def:scheduler-invariant-communication-model}
	A communication model $\acommunicationmodel$ is \emph{scheduler-invariant} if for all MSCs $M$,
	$\linearisationsof{\msc}{\acommunicationmodel}\neq\emptyset$ implies that
	$\linearisationsof{\msc}{\acommunicationmodel}=\linearisationsof{\msc}{}$.
\end{defi}

\begin{exa}
  $\synchmodel$ is not scheduler-invariant. Consider the MSC $M$ in Figure~\ref{fig:rsc_ex}. It is linearisable in $\synchmodel$ because it admits the linearisation $!m_1?m_1!m_2?m_2!m_3?m_3$. However, it also admits the linearisation $!m_1?m_1!m_2!m_3?m_2?m_3$ that does not belong to $\executionsofmodel{\synchmodel}$.
\end{exa}

\begin{exa}
  $\bagmodel$ is scheduler-invariant, because $\linearisationsof{\msc}{}=\linearisationsof{\msc}{\bagmodel}$ for all MSCs $M$ (by definition of $\bagmodel$).
\end{exa}

For the $\ppmodel$, it is maybe less obvious that the model is scheduler-invariant. We now formally prove that result, and as a first step we establish the following lemma.

\begin{lem}\label{lem:reformulation-of-ppmodel-def}
    Let $e$ be an execution and  $M=\mscof{e}$.
    Then $e$ is an execution of $\ppmodel$ if and only if
    for any two send events $s_1=\send{p}{q}{\msg_1}$ and $s_2=\send{p}{q}{\msg_2}$ in $\sendeventsof{e}$, with $s_1 \porderof{M} s_2$,
        one of the two holds:
        \begin{itemize}
            \item $s_2$ is unmatched, or
            \item there exist $r_1,r_2$ such that $r_1 \porderof{M} r_2$, $\source(r_1)=s_1$, and $\source(r_2)=s_2$.
        \end{itemize}
\end{lem}

\begin{proof}
    Assume that $e$ is a $\ppmodel$ execution.
    Let $s_1=\send{p}{q}{\msg_1}$ and $s_2=\send{p}{q}{\msg_2}$ be two send events in $\sendeventsof{e}$ such that $s_1 \porderof{M} s_2$.
    Then $s_1<s_2$ in $e$, because $<$ is a linearisation of $\porderof{M}$.
    By  definition of $\ppmodel$, $s_2$ is unmatched or there exist $r_1,r_2$ such that $r_1 < r_2$, $\source(r_1)=s_1$, and $\source(r_2)=s_2$.
    In the second case, $r_1 < r_2$ implies that
    $r_1 \porderof{M} r_2$, because both $r_1$ and $r_2$ occur on the same process $q$.
    Conversely, assume that $e$ and $M$ satisfy the above reformulation of the definition of $\ppmodel$. 
    Let $s_1=\send{p}{q}{\msg_1}$ and $s_2=\send{p}{q}{\msg_2}$ be two send events in $\sendeventsof{e}$ such that $s_1 < s_2$.
    Then $s_1 \porderof{M} s_2$
    because $s_1$ and $s_2$ occur on the same process $p$.
    By the reformulation of the definition of $\ppmodel$, $s_2$ is unmatched or there exist $r_1,r_2$ such that $r_1 \porderof{M} r_2$, $\source(r_1)=s_1$, and $\source(r_2)=s_2$.
    In the second case, $r_1 \porderof{M} r_2$
    implies that $r_1 < r_2$ because $<$ is a  linearisation of $\porderof{M}$.
\end{proof}

\begin{prop}\label{prop:pp-is-scheduler-invariant}
	$\ppmodel$, $\causalmodel$, and $\bagmodel$ are scheduler-invariant.
\end{prop}
\begin{proof}
    It is obvious for $\bagmodel$ because $\linearisationsof{M}{}=\linearisationsof{M}{\bagmodel}$. For $\causalmodel$, it is enough to observe that the definition of $\causalmodel$ (Definition~\ref{def:causal-model}) only depends on the partial order $\porderof{M}$ induced by the MSC $M=\mscof{e}$.
    For $\ppmodel$, let $M\in\mscsetofmodel{\ppmodel}$ 
    and  $e$ be a linearisation of $M$.
    We show that $e\in\executionsofmodel{\ppmodel}$.
    By definition of $\mscsetofmodel{\ppmodel}$, 
    there is an execution 
    $e'\in\executionsofmodel{\ppmodel}$
    such that $\mscof{e'}=M$.
    By Lemma~\ref{lem:reformulation-of-ppmodel-def},
    $e$ is also a $\ppmodel$ execution.
\end{proof}

\begin{prop}
    If a communication model $\acommunicationmodel$ is scheduler-invariant, and $\executionsofmodel{\synchmodel}\subseteq\executionsofmodel{\acommunicationmodel}$, then it is scheduler-insensitive.
\end{prop}

\begin{proof}
    Let $\msc\in\mscsetofmodel{\synchmodel}$.  Assume $e\in\linearisationsof{\prefixclosureof{\msc}}{\acommunicationmodel}$. By definition, there is an MSC $\msc'\in\prefixclosureof{\msc}$ such that $e\in\linearisationsof{\msc'}{\acommunicationmodel}$.
    On the other hand, since $\executionsofmodel{\synchmodel}\subseteq\executionsofmodel{\acommunicationmodel}$,
    there is an execution $e_1\in\linearisationsof{\msc}{\acommunicationmodel}$. Let $e_2$ be the linearisation of $M'$ induced by $e_1$. 
    Let $e_1\setminus e_2$ be the sequence of actions obtained from $e_1$ by removing all actions of $e_2$. Then $\mscof{e\cdot (e_1\setminus e_2)}=M=\mscof{e_1}$. Since 
    $\acommunicationmodel$ is scheduler-invariant, $e\cdot (e_1\setminus e_2)\in\linearisationsof{\msc}{\acommunicationmodel}$.
    This shows that $e\in\prefixclosureof{\linearisationsof{M}{\acommunicationmodel}}$.
\end{proof}


Another example of a scheduler-insensitive communication model is the 
synchronous communication model (remember that it is not scheduler-invariant).

\begin{prop}
    The communication model $\synchmodel$ is scheduler-insensitive.
\end{prop}

\begin{proof}
    The proof is similar to the one for the previous proposition. Simply, we have that $e\cdot (e_1\setminus e_2)\in\linearisationsof{\msc}{\synchmodel}$
    because $e$ and $e_1\setminus e_2$ are both synchronous.
\end{proof}

We now show that the $\ppmodel$ and the $\bagmodel$, when bounded, are also scheduler-insensitive. We write $\ppmodel[k]$ and $\bagmodel[k]$ for the $k$-bounded versions of $\ppmodel$ and $\bagmodel$ respectively.

\begin{prop}\label{prop:bounded-scheduler-insensitive}
    For all $k\geq 1$, the communication models $\ppmodel[k]$ and $\bagmodel[k]$ are scheduler-insensitive.
\end{prop}

\begin{proof}
    By contradiction, assume that $\ppmodel[k]$ (respectively $\bagmodel[k]$) is not scheduler-insensitive. Then there is an MSC $M\in\mscsetofmodel{\synchmodel}$ and an execution $e\in\linearisationsof{\prefixclosureof{M}}{\ppmodel[k]}$ such that $e\notin\prefixclosureof{\linearisationsof{M}{\ppmodel[k]}}$. Fixing $M$, we can pick $e$ of maximal length
    and therefore assume that $e$ is a partial linearisation of $M$ in $\ppmodel[k]$ that is a deadlock. 
    For every process $p$, let $a_p$ be the next action of $p$ in $M$ that is not executed in $e$ (if $p$ did not finish its part of $M$, otherwise $a_p$ is undefined); we say that $p$ waits on process $q$ if either $a_p=\send{p}{q}{m}$ (i.e., $q$ must consume messages to make some room for $p$ to stop blocking on sending), or $a_p=\recv{q}{p}{m}$ (i.e., $q$ must send a message to $p$ because the queue is currently empty). Since there are finitely many processes and there is at least one process $p$ that waits on another process $q$ (otherwise $e$ would be a complete linearisation of $M$), there is a cyclic sequence of processes $p_1,\ldots,p_{n-1},p_n=p_1$ such that $p_i$ waits on $p_{i+1}$ for all $i\in\{1,\ldots,n-1\}$.

    Now, let $\eta_p$ be the event of $M$ corresponding to $a_p$ for every process $p$ that did not finish its part of $M$, and let $\epsilon_q$ be the event of $M$ that would unblock $p$ if it occurred. We take some time to clarify the definition of $\eta_p$ and $\epsilon_q$.
    \begin{itemize}
      \item $\eta_p$ is the first event of $M$ on process $p$ that is not an event of $e$ (if $p$ did not finish its part of $M$ within $e$, otherwise $\eta_p$ is not defined);
      \item If $a_p=\send{p}{q}{m}$, then $\epsilon_q$ is the first receive event of $M$ on process $q$ labelled with $\recv{p}{q}{m}$ that is not an event of $e$; note that $\epsilon_q$ is necessarily defined, otherwise $e\cdot a_p$ would be an execution of $\ppmodel[k]$, which would contradict the choice of $e$;
      \item If $a_p=\recv{q}{p}{m}$, then $\epsilon_q$ is the first send event of $M$ on process $q$ labelled with $\send{q}{p}{m}$ that is not an event of $e$; similarly, $\epsilon_q$ is necessarily defined, otherwise $e\cdot a_p$ would be an execution of $\ppmodel[k]$, which would contradict the choice of $e$. Moreover, $\epsilon_q=\source(\eta_p)$.
    \end{itemize}
    
    Finally, let $<_s$ be an arbitrary synchronous linearisation of $M$ (remember that $M\in\mscsetofmodel{\synchmodel}$). Then, by definition of $\eta_p$ and $\epsilon_p$, we have that 
    $$\eta_p \leq_s \epsilon_p$$ 
    for all processes $p$ ($\eta_p$ is the first ``undone'' event of $p$, whereas $\epsilon_p$ is \emph{some} undone event of $p$). Moreover,
    $$\mbox{if $p$ waits on $q$, then }\epsilon_q <_s \eta_p. $$
    Indeed, if $p$ waits on $q$ because $a_p=\send{p}{q}{m}$, then $\epsilon_q$ is a receive event of $q$ that happens on $q$ before the receive event matching $\eta_p$, and if $p$ waits on $q$ because $a_p=\recv{q}{p}{m}$, then  
    $\epsilon_q$ is a send event that matches $\eta_p$, therefore $\epsilon_q$ happens immediately before $\eta_p$ in $<_s$.
    
  We therefore have
  $$
  \eta_{p_1} \leq_s \epsilon_{p_{1}} <_s \eta_{p_{n-1}} \leq_s \epsilon_{p_{n-1}} <_s \eta_{p_{n-2}} \leq_s \ldots <_s \eta_{p_{2}} \leq_s \epsilon_{p_{2}} <_s \eta_{p_1}
  $$
  hence a contradiction.
\end{proof}


Figure~\ref{fig:com-model-properties} summarises which of the communication models we consider satisfy the properties of scheduler-invariance and scheduler-insensitiveness.

\begin{figure}[ht]
    \centering
    \begin{tabular}{|c|c|c|}
        \hline
        Communication model & Scheduler-invariant & Scheduler-insensitive \\
        \hline
        $\synchmodel$ & No & Yes \\
        $\ppmodel$ & Yes & Yes \\
        $\causalmodel$ & Yes & Yes \\
        $\mbmodel$ & No & No \\
        $\busmodel$ & No & No \\
        $\bagmodel$ & Yes & Yes \\
        $\ppmodel[k]$ for $k\geq 1$ & No & Yes \\
        $\bagmodel[k]$ for $k\geq 1$ & No & Yes \\
        \hline
    \end{tabular}
    \caption{Properties of communication models}
    \label{fig:com-model-properties}
\end{figure}

	\section{Global Types}\label{sec:global_types}

\subsection{Syntax and Choreography Automata Semantics}

In this section we formally define global types, their semantics in terms of languages of sequences of ``synchronous actions'' (that we call \emph{arrows}), which goes through identifying global types with an automaton. We also stress how our notion of global type goes beyond standard 
definitions~\cite{DBLP:conf/popl/HondaYC08} of global types.

\begin{defi}[Arrow Alphabet]
An \emph{arrow} is a triple $(p,q,m)\in\Procs\times\Procs\times\Messages$ with $p\neq q$;
we often write $\marrow{p}{q}{m}$ instead of $(p,q,m)$, and write $\labelalphabet$
to denote the finite set of arrows.
\end{defi}

\begin{defi}[Global Types]
    A \emph{global type} $\gt$ 
    is defined by the following grammar:
    $$
    \gt ::= \mathsf{end} \mid \gtlabel{p}{q}{m};\ \gt \mid \gt+\gt \mid X \mid \mathsf{rec}~X.\gt
    $$
    where $\mathsf{rec}~X.\gt$ binds the variable $X$ in $\gt$,
    and only terms where every variable is bound are considered as global types.
\end{defi}

Our definition encompasses a larger class of global types than the standard ones. It allows for more liberal behaviours on two aspects: we allow arbitrary choices, including non sender-driven choices (see Definition~\ref{def:sender-driven} below), and choices between termination and continuation.

\begin{exa}
    The following 
    $$\gtlabel{p}{q}{m_1};\ \big( \gtlabel{p}{r}{m_2};\ \mathsf{end} + \gtlabel{q}{p}{m_2'};\ \mathsf{end}\big)$$ 
    is a global type describing a protocol starting with $p$ sending a message $m_1$ to $q$; after that step, either $p$ sends a message $m_2$ to $r$ or $q$ sends a message $m_2'$ to $p$. This is not a ``standard'' global type, as the choice between 
    $\gtlabel{p}{r}{m_2}$ and  $\gtlabel{q}{p}{m_2'}$ is not a sender-driven choice.
\end{exa}

\begin{exa}
    The following 
    $$
    \mathsf{rec}~X.\ \mathsf{end} + \gtlabel{p}{q}{m};\ X 
    $$
    is a global type describing a protocol where $p$ sends an arbitrary number of messages $m$ to $q$.
    This is not a ``standard'' global type,  because of the choice between an end and a continuation.
\end{exa}

We may associate with a global type $\gt$ a non-deterministic finite state automaton $\autof{\gt}$ over the alphabet 
$\labelalphabet$, sometimes called the \emph{choreography automaton}~\cite{barbanera:hal-03005377}. The states of $\autof{\gt}$ are the subterms of $\gt$, the initial state is $\gt$ itself, the accepting state is $\mathsf{end}$, and the transitions are defined as expected:
\begin{itemize}
    \item $\mathsf{end}$ has no outgoing transitions
    \item the state $\gtlabel{p}{q}{m};\ \gt$ has an outgoing transition to the state $\gt$ labelled with the arrow $\gtlabel{p}{q}{m}$
    \item the state $\gt_1+\gt_2$ is a state with two $\varepsilon$-transitions towards $\gt_1$ and $\gt_2$
    \item $X$ is a state with an outgoing $\varepsilon$-transition towards its enclosing term $\mathsf{rec}~X.\ \gt$
    \item $\mathsf{rec}~X.\ \gt$ is a state with an outgoing $\varepsilon$-transition towards $\gt$.
\end{itemize}

\begin{figure}[t]
    \begin{tikzpicture}
    \node[state, initial, initial text={}, accepting] (q0) at (0,0) {$q_0$};
    \node[state] (q1) at (2,0) {$q_1$};
    \node[state] (q2) at (2,2) {$q_2$};
    \draw[->, bend left=20] (q0) edge node[above] {$\gtlabel{p}{q}{a}$} (q1);
    \draw[->] (q1) edge node[right] {$\gtlabel{q}{r}{b}$} (q2);
    \draw[->, bend left=20] (q1) edge node[below] {$\gtlabel{q}{p}{c}$} (q0);
    \draw[->, bend right=20] (q2) edge node[above,sloped] {$\gtlabel{r}{p}{d}$} (q0);
\end{tikzpicture}
    \caption{An example of a global type with three processes $p$, $q$, and $r$, and four messages $a$, $b$, $c$, and $d$.}\label{fig:ex-global-type}
\end{figure}
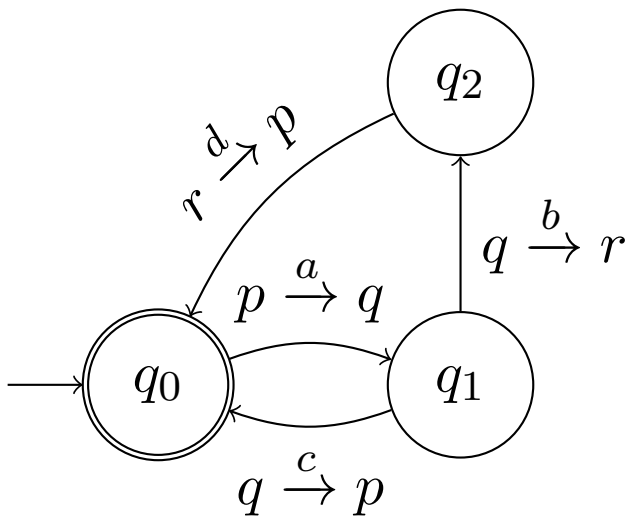

\begin{exa}\label{ex:global-type}
    The global type 
    $$
    \mathsf{rec}~X.\ \mathsf{end}+\gtlabel{p}{q}{a};\ (\gtlabel{q}{p}{c};\ X+\gtlabel{q}{r}{b};\ \gtlabel{r}{p}{d};\ X)
    $$
    can be represented as the NFA in Figure~\ref{fig:ex-global-type}.
\end{exa}

We quickly recall the definition of sender-driven choice.

\begin{defi}[Sender-driven choice]\label{def:sender-driven}
    A global type $\gt$ has sender-driven choices
    if for all states $s$ of $\detof{\autof{\gt}}$, if $\gtlabel{p}{q}{m}$ and
    $\gtlabel{p'}{q'}{m'}$ label two transitions outgoing from $s$,
    then $p=p'$.
\end{defi}

\begin{exa}
    The global type in Figure~\ref{fig:ex-global-type} has sender-driven choices, as all choices are made by the sender of the message.
    However, the global type in Figure~\ref{fig:mqtt-subtype} does not have sender-driven choices, as its initial state offers a choice between $\gtlabel{c_1}{b}{p}$ and $\gtlabel{c_2}{b'}{end}$, which have different senders.
\end{exa}

\begin{rem}
    In the remainder, we always identify a global type $\gt$ with its choreography automaton $\autof{\gt}$.
\end{rem}

\subsection{MSC Semantics of Global Types\label{sec:msc-semantics-of-gt}}

In this section, we associate a global type with a language of MSCs. A word in $\languageofnfa{\gt}$ is a sequence of arrows, and we can associate with it an MSC. However, the same  MSC can be represented by several sequences of arrows depending on the chosen order (e.g.,  two arrows with disjoint pairs of processes commute). We therefore define the semantics of a global type in terms of MSCs as the set of MSCs that admit at least one representation as a sequence of arrows in $\languageofnfa{\gt}$.

Now, let  $\executionofencoding{w}$
denote the synchronous execution obtained 
after replacing each arrow $\marrow{p}{q}{m}$ of $w$ with  $\send{p}{q}{m}\cdot\recv{p}{q}{m}$ and let  $\mscof{w}$ be short for  $\mscof{\executionofencoding{w}}$.

\begin{exa}
    Consider the global type 
    $$
        \gt=\left\{\begin{array}{ll} 
            & \gtlabel{p_1}{q_1}{m_1};\ \gtlabel{p_2}{q_2}{m_2};\ \mathsf{end} \\
            + & \gtlabel{p_2}{q_2}{m_2};\ \gtlabel{p_1}{q_1}{m_1};\ \mathsf{end}
        \end{array}\right.
    $$
    Then $\languageofnfa{\gt}$ is the set
    $\{ \gtlabel{p_1}{q_1}{m_1}\cdot \gtlabel{p_2}{q_2}{m_2},\ \gtlabel{p_2}{q_2}{m_2}\cdot\gtlabel{p_1}{q_1}{m_1}\}.$
    Both sequences $w_{12}$ and $w_{21}$ of this set denote the same MSC, i.e., $\mscof{w_{12}}=\mscof{w_{21}}$. However, if we had
    $\{p_1,q_1\}\cap\{p_2,q_2\}\neq\emptyset$, then the two arrows would not commute,
    and the two sequences would denote different MSCs.
\end{exa}

\begin{defi}[MSC semantics of Global Types]
The MSC language of a global type $\gt$ is defined as 
$$
\existentialmsclanguageof{\gt}\eqdef \{\labeltomsc{w}\mid w\in\labellanguageof{\gt}\}.
$$
\end{defi}

\subsection{Execution Semantics of Global Types\label{sec:exec-semantics-of-gt}}

We conclude with the execution semantics of 
a global type. This semantics is parametric in a communication model $\acommunicationmodel$,
and is defined as the set of executions that are linearisations of an MSC 
of the MSC language of the global type.

\begin{defi}[Global Type Semantics]\label{def:global-type-language}
    Let $\gt$ be a global type and $\acommunicationmodel$ a communication model. 
    The language of $\gt$ in $\acommunicationmodel$ is the set
    $$
    \executionsof{\gt}{\acommunicationmodel}\eqdef
    \bigcup\{\linearizationsof{M}{\acommunicationmodel}\mid M\in\existentialmsclanguageof{\gt}\}.
    $$
\end{defi}

\begin{exa}\label{ex:global-type-semantics}
    Consider the global type 
    $$
    \gt=\gtlabel{p_1}{q}{a};\ \gtlabel{p_2}{q}{b};\ \mathsf{end}
    $$
    with $p_1\neq p_2$. Then $\existentialmsclanguageof{\gt}=\{M\}$, where $M$ is the MSC
    \begin{tikzpicture}[scale=0.7]
        \draw (0,0) -- (0,1); \draw[->] (0,0.8) -- (1,0.8) node[midway, above] {$a$};
        \draw (1,0) -- (1,1); \draw[->] (2,0.2) -- (1,0.2) node[midway, above] {$b$};
        \draw (2,0) -- (2,1);
    \end{tikzpicture}
    and it holds that 
    $$
    \begin{array}{rclrcl}
    \executionsof{\gt}{\synchmodel} & = & \{!a.?a.!b.?b\}
    &
    \executionsof{\gt}{\mbmodel} & = & \executionsof{\gt}{\synchmodel}\ \cup\
        \{!a.!b.?a.?b\}
    \\[1em]
    \executionsof{\gt}{\ppmodel}& = & \executionsof{\gt}{\mbmodel}\ \cup\  
        \{!b.!a.?a.?b\}
    &
    \executionsof{\gt}{\bagmodel}& = & \executionsof{\gt}{\ppmodel}.
    \end{array}
    $$
    If $p_1= p_2$, on the other hand, then
    $$
    \executionsof{\gt}{\synchmodel}=\{!a.?a.!b.?b\}
    \qquad
    \executionsof{\gt}{\mbmodel}= \executionsof{\gt}{\synchmodel} \cup
        \{!a.!b.?a.?b\} = \executionsof{\gt}{\ppmodel} = \executionsof{\gt}{\bagmodel}.
    $$
\end{exa}

The next proposition formalises that the language of a global type is monotonic, in the sense that a more relaxed communication model yields more executions. It is bounded from below by the synchronous semantics (assuming that we only consider communication models that contain at least $\synchmodel$) and from above by the peer-to-peer semantics.

\begin{prop}\label{prop:impact-of-comm-model-on-gt-semantics}
    Let $\acommunicationmodel_1$ and $\acommunicationmodel_2$ be two communication models such that 
    $\executionsofmodel{\synchmodel}\subseteq\executionsofmodel{\acommunicationmodel_1}\subseteq\executionsofmodel{\acommunicationmodel_2}$.
    Then, for all global types $\gt$, it holds that
    $$
    \executionsof{\gt}{\synchmodel}\ \subseteq\
    \executionsof{\gt}{\acommunicationmodel_1}\ \subseteq\ \executionsof{\gt}{\acommunicationmodel_2}\
    \subseteq\ \executionsof{\gt}{\ppmodel}.
    $$
    In particular, $\executionsof{\gt}{\bagmodel}=\executionsof{\gt}{\ppmodel}$.
\end{prop}

\begin{proof}
    It follows directly from Definition~\ref{def:global-type-language} and the monotonicity of 
    $\linearizationsof{M}{\acommunicationmodel}$ wrt $\acommunicationmodel$,
    as well as the fact that any linearisation of a synchronous MSC is a
    $\ppmodel$ execution.
\end{proof}

Example~\ref{ex:global-type-semantics} shows how the semantics of a global type may vary depending on the communication model, but also may coincide for different communication models. An extreme case is a global type whose semantics is the same in all communication models. This happens when the global type enforces a strict order between sends and receives, for instance when 
the global type is sender-driven, and every arrow
of the form $\gtlabel{p}{q}{m_1}$ can only be followed by an arrow of the form
$\gtlabel{q}{r}{m_2}$ for some process $r$; indeed, in that case, every MSC of $\existentialmsclanguageof{\gt}$ admits a unique linearisation, which is the synchronous one.

	\section{Monotonicity of Realisability}\label{sec:realisability}

\subsection{Projection\label{sec:projection}}

In this section, we define the projection of a global type onto a set of communicating finite state machines (CFSMs).

The projection of a global type $\gt$ on a process $p$ is the CFSM $\gt_p$ obtained by 
replacing each arrow $\marrow{q}{r}{\msg}$ of a transition
of $\gt$ by the corresponding action of $p$ (either $\send{p}{r}{\msg}$ if $p=q$, or $\recv{q}{p}{\msg}$ if $p=r$, 
or $\varepsilon$ otherwise).

\begin{defi}[Projected system of CFSMs]\label{def:projected-system}
    The projected system of CFSMs, $\projectionof{\gt}$, 
    associated with a global type $\gt$ is the tuple $(\gt_p)_{p\in\Procs}$.
\end{defi}

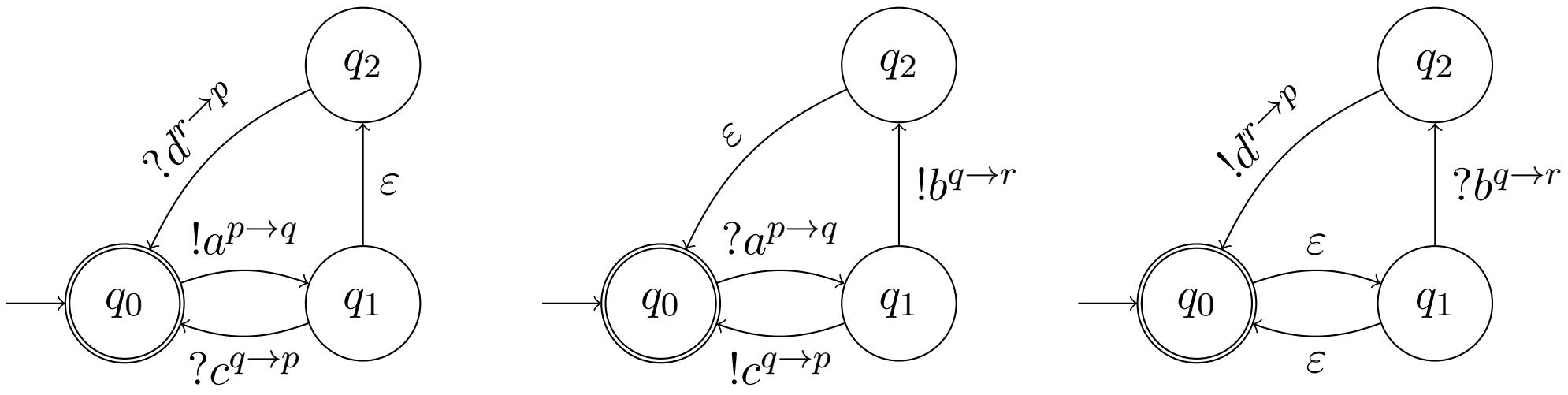
\begin{figure}[t]
    \centering
    \begin{tikzpicture}
    \begin{scope}[xshift=-4.5cm]
        \node[state, initial, initial text={}, accepting] (q0) at (0,0) {$q_0$};
        \node[state] (q1) at (2,0) {$q_1$};
        \node[state] (q2) at (2,2) {$q_2$};
        \draw[->, bend left=20] (q0) edge node[above] {$\send{p}{q}{a}$} (q1);
        \draw[->] (q1) edge node[right] {$\varepsilon$} (q2);
        \draw[->, bend left=20] (q1) edge node[below] {$\recv{q}{p}{c}$} (q0);
        \draw[->, bend right=20] (q2) edge node[above,sloped] {$\recv{r}{p}{d}$} (q0);
    \end{scope}
    \begin{scope}
        \node[state, initial, initial text={}, accepting] (q0) at (0,0) {$q_0$};
        \node[state] (q1) at (2,0) {$q_1$};
        \node[state] (q2) at (2,2) {$q_2$};
        \draw[->, bend left=20] (q0) edge node[above] {$\recv{p}{q}{a}$} (q1);
        \draw[->] (q1) edge node[right] {$\send{q}{r}{b}$} (q2);
        \draw[->, bend left=20] (q1) edge node[below] {$\send{q}{p}{c}$} (q0);
        \draw[->, bend right=20] (q2) edge node[above,sloped] {$\varepsilon$} (q0);
    \end{scope}
    \begin{scope}[xshift=4.5cm]
        \node[state, initial, initial text={}, accepting] (q0) at (0,0) {$q_0$};
        \node[state] (q1) at (2,0) {$q_1$};
        \node[state] (q2) at (2,2) {$q_2$};
        \draw[->, bend left=20] (q0) edge node[above] {$\varepsilon$} (q1);
        \draw[->] (q1) edge node[right] {$\recv{q}{r}{b}$} (q2);
        \draw[->, bend left=20] (q1) edge node[below] {$\varepsilon$} (q0);
        \draw[->, bend right=20] (q2) edge node[above,sloped] {$\send{r}{p}{d}$} (q0);
    \end{scope}
\end{tikzpicture}
    \caption{A system of CFSMs obtained by projecting the global type of Figure~\ref{fig:ex-global-type}.}
    \label{fig:projection_ex}
\end{figure}

\begin{exa}\label{ex:projection}
    Consider the  system of CFSMs  in Figure~\ref{fig:projection_ex}. This system can be obtained by projecting the  global type  of Figure~\ref{fig:ex-global-type}.
\end{exa}

The following proposition relates the MSC language of a global type with the synchronous semantics of its projection.

\begin{prop}\label{prop:msc-synch-inclusion}
    For all global types $\gt$, 
    $
    \existentialmsclanguageof{\gt} \subseteq 
    \msclanguageofsystem{\projectionof{\gt}}{\synchmodel}.
    $
\end{prop}
\begin{proof}
    Let $M\in\existentialmsclanguageof{\gt}$.
    By definition of $\existentialmsclanguageof{\gt}$, there is a word $w\in\languageofnfa{\gt}$ such that
    $M=\mscof{w}$. Let $\rho$ be an accepting run of $\gt$ on $w$. For every $p\in\Procs$, let $\rho_p$ be the run of $\gt_p$
    obtained by projecting $\rho$ on $p$ (each transition of $\rho$ labelled with an arrow that does not involve $p$ becomes an $\varepsilon$-transition of $\gt_p$, see Definition~\ref{def:projected-system}).
    Then $\rho_p$ is an accepting run of $\gt_p$ on $\projofon{\executionofencoding{w}}{p}$, therefore 
    $\executionofencoding{w}\in\executionsofcfsms{\projectionof{\gt}}{\synchmodel}$ (by Definition~\ref{def:executions-of-cfsms}), and
    $M\in\msclanguageofsystem{\projectionof{\gt}}{\synchmodel}$.
\end{proof}

\subsection{A Parametric Notion of Realisability\label{sec:realisability-definition}}
We have finally  collected all the definitions needed to introduce our notion of realisability
of global types that is parametric in a given communication model.

\begin{defi}[Deadlock-free realisability]\label{def:realisability}
    A global type $\gt$ is \emph{deadlock-free realisable}\footnote{We sometimes say simply \emph{realisable} instead of \emph{deadlock-free realisable}.}
    in the communication model
    $\acommunicationmodel$
    if there is a system $\cfsms$ such that the following two conditions hold:
    \begin{description}
    \item[(CC)] $\executionsof{\cfsms}{\acommunicationmodel} = 
                \executionsof{\gt}{\acommunicationmodel}$
    \item[(DF)] $\cfsms$ is deadlock-free in $\acommunicationmodel$.
    \end{description}
\end{defi}

Condition~(CC) of Definition~\ref{def:realisability} corresponds to  \emph{choreography conformance}: the executions of the system do not 
deviate from the ones specified by the global type. Condition~(DF) ensures that the system is deadlock-free in the communication model $\acommunicationmodel$.
These two conditions reflect the two main properties that the local types obtained from the projection of a global type are expected to enforce on a message-passing program.
Said differently, deadlock-free realisable global types in $\acommunicationmodel$ are the ones that, when used for local typing through projection, ensure that the program 
will not ``go wrong'' if it is executed in 
$\acommunicationmodel$.\footnote{
    In the MPST literature, the term \emph{projectability} is often used to refer to 
    this property.}

Deadlock-free realisability is equivalent to the notion of 
\emph{safe realisability} of~\cite{DBLP:journals/tcs/AlurEY05} 
when $\acommunicationmodel$ is $\ppmodel$ or $\synchmodel$.
This is not the case for other communication models. We believe that our definition better captures the intuition that the system ``does not get stuck''.

We recall a classical result, briefly stated in~\cite{DBLP:journals/tcs/AlurEY05} (see also~\cite{DGLP25}), that states that
$\projectionof{\gt}$ is the best system candidate for realising $\gt$ (\emph{canonicity of projection}). We say that an NFA is \emph{pruned}
if every state belongs to at least one accepting path. Note that we can always prune an NFA without changing its language.
Then, assuming that $\executionsofmodel{\acommunicationmodel}\supseteq\executionsofmodel{\synchmodel}$, 
a pruned global type $\gt$ is deadlock-free realisable in $\acommunicationmodel$ if and only if the two conditions of Definition~\ref{def:realisability} hold for $\cfsms=\projectionof{\gt}$.
In the remainder, we always implicitly assume that global types are pruned, and that deadlock-free realisability is defined 
according to Definition~\ref{def:realisability} with $\cfsms=\projectionof{\gt}$.

\begin{exa}\label{ex:not-mb-realisable}
    The global type $\gt=\gtlabel{p_1}{q}{a};\ \gtlabel{p_2}{q}{b};\ \mathsf{end}$ 
    (see also Example~\ref{ex:global-type-semantics}) is deadlock-free realisable in $\synchmodel$ and $\ppmodel$, but it is not in $\mbmodel$.
    Indeed, the projected system $\projectionof{\gt}$ 
    admits the $\mbmodel$-execution $!b.!a$ that cannot be completed in $\executionsof{\gt}{\mbmodel}$, therefore $\projectionof{\gt}$  violates condition~(DF) of Definition~\ref{def:realisability}; by the canonicity of projection recalled above, it shows that $\gt$ is not deadlock-free realisable in $\mbmodel$. On the other hand, it would be safe realisable in $\mbmodel$ according to~\cite{DBLP:journals/tcs/AlurEY05}, as every MSC of $\projectionof{\gt}$ can be completed to an MSC of $\gt$.
\end{exa}

\begin{exa}
    The global type in Figure~\ref{fig:ex-global-type} is deadlock-free realisable in any communication model that contains $\synchmodel$.
    Indeed, the projected system of CFSMs (Figure~\ref{fig:projection_ex}) is equivalent to the one in Figure~\ref{fig:cfsm_ex}, which is deadlock-free. 
    Moreover, the executions of the projected system are exactly those of the global type, as this global type is sender-driven and every arrow $\gtlabel{p}{q}{m}$ in it can only be followed by an arrow sent by $q$ (see Section~\ref{sec:exec-semantics-of-gt}).
\end{exa}

\begin{exa}
    The global type $\gt=\gtlabel{p_1}{q_1}{m_1};\ \gtlabel{p_2}{q_2}{m_2}; \ \mathsf{end}$ is realisable in $\synchmodel$;
    indeed, it is deadlock-free 
    and $\executionsof{\gt}{\synchmodel}=\{!m_1?m_1!m_2?m_2,!m_2?m_2!m_1?m_1\}=\executionsof{\projectionof{\gt}}{\synchmodel}$.
\end{exa}

\begin{exa}
    The global type $\gt$ in Figure~\ref{fig:mqtt-subtype} is deadlock-free realisable in $\synchmodel$.
    Indeed, it can be checked that the synchronous executions of 
    $\projectionof{\gt}$ are exactly the executions $\executionofencoding{w}$ for the sequences of arrows $w$ accepted by 
    $\gt$, up to the commutation of the two last arrows $\gtlabel{b}{c_1}{end}$ and $\gtlabel{b'}{c_2}{end}$. 
    It therefore holds that $\executionsof{\projectionof{\gt}}{\synchmodel} = \executionsof{\gt}{\synchmodel}$.
    Moreover, the projected system is deadlock-free in $\synchmodel$. The only risk of deadlock would be that $c_2$ terminates while $b$ still has a publication to forward to it;
    this cannot happen, since $b'$ sends its final end message to $c_2$ only after receiving the done message of $b$, that is, once $c_1$ has finished and all its publications have been acknowledged by $c_2$.
\end{exa}

\begin{exa}
    \label{ex:pp-not-bag-realisable}
    The global type $\gt=\gtlabel{p}{q}{m};\ \gtlabel{p}{q}{m};\ \mathsf{end}$ is deadlock-free realisable in 
    $\ppmodel$, but not in $\bagmodel$. Indeed, its projection is the system considered in Example~\ref{ex:executions-of-cfsms-2}
    that admits a non-synchronous MSC in $\bagmodel$.
\end{exa}

The following proposition reformulates conformance as an MSC property.
\begin{prop}
    \label{prop:msc-version-of-cond1-of-realizability}
    Assume $\executionsofmodel{\acommunicationmodel}\supseteq\executionsofmodel{\synchmodel}$.
    Condition~(CC) of Definition~\ref{def:realisability} is equivalent to
    $$
        \mbox{(CC')} \quad \mscsofcfsms{\cfsms}{\acommunicationmodel} \subseteq \existentialmsclanguageof{\gt}.
    $$
\end{prop}

\begin{proof}
    We establish the equivalence between Condition~(CC) of Definition~\ref{def:realisability} and Condition~(CC').
    We prove the two implications separately.
    \begin{itemize}
        \item[$\Rightarrow$]
            Assume that Condition~(CC) of Definition~\ref{def:realisability} holds.
            Let $M\in\mscsofcfsms{\cfsms}{\acommunicationmodel}$; we prove that
            $M\in\existentialmsclanguageof{\gt}$.
            By definition of $\mscsofcfsms{\cfsms}{\acommunicationmodel}$, there exists an execution $e\in\executionsof{\cfsms}{\acommunicationmodel}$ such that $M=\mscof{e}$. By Condition~(CC) of Definition~\ref{def:realisability}, $e\in\executionsof{\gt}{\acommunicationmodel}$.
            By Definition~\ref{def:global-type-language}, $\mscof{e}\in\existentialmsclanguageof{\gt}$, which shows (CC').
        \item[$\Leftarrow$] 
            Assume that Condition~(CC') holds.
            We prove that Condition~(CC) of Definition~\ref{def:realisability} holds
            by showing the two inclusions.
            \begin{itemize}
                \item Let $e\in\executionsof{\cfsms}{\acommunicationmodel}$.
                    By Definition~\ref{def:executions-of-cfsms}, $\mscof{e}\in\mscsofcfsms{\cfsms}{\acommunicationmodel}$.
                    By Condition~(CC'), $\mscof{e}\in\existentialmsclanguageof{\gt}$, which means that $e\in\executionsof{\gt}{\acommunicationmodel}$.
                    Thus, $\executionsof{\cfsms}{\acommunicationmodel} \subseteq \executionsof{\gt}{\acommunicationmodel}$.
                \item Let $e\in\executionsof{\gt}{\acommunicationmodel}$.
                    By Definition~\ref{def:global-type-language}, $\mscof{e}\in\existentialmsclanguageof{\gt}$.
                    By Condition~(CC'), $\mscof{e}\in\mscsofcfsms{\cfsms}{\acommunicationmodel}$, which means that $e\in\executionsof{\cfsms}{\acommunicationmodel}$.
                    Thus, $\executionsof{\gt}{\acommunicationmodel} \subseteq \executionsof{\cfsms}{\acommunicationmodel}$.
            \end{itemize}
    \end{itemize}
\end{proof}


\begin{exa}
    The global type $\gt$ in Figure~\ref{fig:mqtt-subtype} is
    deadlock-free realisable in $\ppmodel$: the communication model does not change the sets of MSCs of the projected system, i.e., $\msclanguageof{\projectionof{\gt}}{\ppmodel} = \msclanguageof{\projectionof{\gt}}{\synchmodel}$, and the projected system is deadlock-free in $\ppmodel$.
\end{exa}

\subsection{Monotonicity of Realisability\label{sec:monotonicity}}

In this section, we study the monotonicity of realisability with respect to communication models. We first observe that deadlock-free realisability is \emph{not} monotonic with respect to communication models in general, then we identify a class of communication models for which deadlock-free realisability is monotonic.

\begin{exa}
    Consider the global type $\gt=\gtlabel{p_1}{q}{a};\ \gtlabel{p_2}{q}{b};\ \mathsf{end}$. As already observed in Example~\ref{ex:not-mb-realisable}, $\gt$ is deadlock-free realisable in $\synchmodel$ and $\ppmodel$, but it is not in $\mbmodel$. However,
    $\executionsofmodel{\synchmodel}\subseteq\executionsofmodel{\mbmodel}\subseteq\executionsofmodel{\ppmodel}$.
    This shows that deadlock-free realisability is not monotonic with respect to communication models in general.
\end{exa}
 
On the other hand, condition (CC) of Definition~\ref{def:realisability} \emph{is} monotonic with respect to communication models: if $\projectionof{\gt}$ satisfies condition (CC) in a communication model, it still satisfies it in a more constrained communication model.

\begin{prop}[Monotonicity of Choreography Conformance]\label{prop:monotonicity-of-cc}
    Assume $\acommunicationmodel_1$ and $\acommunicationmodel_2$ are two communication models
    such that 
    $\executionsofmodel{\synchmodel}\subseteq \executionsofmodel{\acommunicationmodel_1}\subseteq\executionsofmodel{\acommunicationmodel_2}$.
    If a global type $\gt$ satisfies condition (CC) in $\acommunicationmodel_2$, then $\gt$ also satisfies condition (CC) in $\acommunicationmodel_1$.
\end{prop}

\begin{proof}
    Immediate from Proposition~\ref{prop:msc-version-of-cond1-of-realizability} and the monotonicity of $\acommunicationmodel\mapsto \msclanguageof{\cfsms}{\acommunicationmodel}$.
\end{proof}

Deadlock-free realisability is therefore not monotonic because of condition (DF). This can be intuitively explained as follows: the effect of relaxing the communication model on deadlocks is twofold: on the one hand, it can fix some deadlocks existing in the more constrained communication model, but on the other hand it can also lead to deadlock configurations that were unreachable in the more constrained communication model. 

There is however a class of communication models for which deadlock-free realisability mostly reduces to condition (CC), and therefore becomes monotonic: the class of scheduler-insensitive communication models (see Definition~\ref{def:scheduler-insensitive-model}). 

We proceed now to the main result of this section: deadlock-free realisability is monotonic with respect to scheduler-insensitive communication models. Before proving this result, we need the following lemma that characterises deadlock-free realisability in terms of MSCs rather than executions, for scheduler-insensitive communication models.

\begin{lem}\label{lem:df-as-msc-property}
    Assume $\acommunicationmodel$ is scheduler-insensitive, 
    then for all global types $\gt$,
    $\gt$ is deadlock-free realisable in $\acommunicationmodel$ if and only if $\projectionof{\gt}$ satisfies condition (CC) in $\acommunicationmodel$, and the following variant of (DF):
    $$
    \mbox{(DF')}\quad
    \msclanguageof{\acceptcompletion{\projectionof{\gt}}}{\acommunicationmodel} \subseteq
    \prefixclosureof{\msclanguageof{\projectionof{\gt}}{\acommunicationmodel}}
    $$
\end{lem}

\begin{proof}
    \begin{itemize}
    \item (DF) implies (DF'):
    remember that, by Definition~\ref{def:deadlock-free}, condition (DF) states that
    $$
    \executionsof{\acceptcompletion{\projectionof{\gt}}}{\acommunicationmodel} \subseteq
    \prefixclosureof{\executionsof{\projectionof{\gt}}{\acommunicationmodel}}
    $$
    Applying the function $e\mapsto\mscof{e}$ on both sides of the inclusion above, we get (DF').
    \item (DF') implies (DF):
    Let $e\in\executionsof{\acceptcompletion{\projectionof{\gt}}}{\acommunicationmodel}$. We show that there is an accepting completion $e'$ of $e$ such that
    $e'\in\executionsof{\projectionof{\gt}}{\acommunicationmodel}$.
    By (DF'), there is an MSC $\msc\in\msclanguageof{\projectionof{\gt}}{\acommunicationmodel}$
    such that $\mscof{e}$ is a prefix of $\msc$.
    By condition (CC), $\msc\in\mscsetofmodel{\synchmodel}$.
    So $e\in\linearisationsof{\prefixclosureof{M}}{\acommunicationmodel}$. By scheduler-insensitivity, $e\in\prefixclosureof{\linearisationsof{M}{\acommunicationmodel}}$.
    We conclude the existence of $e'\in \linearisationsof{M}{\acommunicationmodel}$ that extends $e$ and is accepting.
    \end{itemize}
\end{proof}

\begin{thm}[Monotonicity of Deadlock-Free Realisability]\label{thm:monotonicity-of-deadlock-free-realisability}
    Assume $\acommunicationmodel_1$ and $\acommunicationmodel_2$ are two communication models
    such that 
    $\executionsofmodel{\synchmodel}\subseteq\executionsofmodel{\acommunicationmodel_1}\subseteq\executionsofmodel{\acommunicationmodel_2}$
    and $\acommunicationmodel_1$ is scheduler-insensitive.
    If a global type $\gt$ is deadlock-free realisable in $\acommunicationmodel_2$, 
    then it is also deadlock-free realisable in $\acommunicationmodel_1$.
\end{thm}
\begin{proof}
    Assume that $\gt$ is deadlock-free realisable in $\acommunicationmodel_2$.
    By Proposition~\ref{prop:monotonicity-of-cc},
    $\projectionof{\gt}$ satisfies condition (CC) in $\acommunicationmodel_1$.
    As observed in the proof of the previous lemma,
    (DF) implies (DF'),
    so $\projectionof{\gt}$ satisfies (DF') in $\acommunicationmodel_2$.
    Now, for a global type $\gt$ that satisfies (CC),
    (DF') is equivalent to 
    $$
    \mbox{(DF'')}\quad
    \mscsofcfsms{\acceptcompletion{\projectionof{\gt}}}{\acommunicationmodel} \subseteq
    \prefixclosureof{\existentialmsclanguageof{\gt}}
    $$
    which is a reformulation that better highlights the monotonicity of the communication model. 
    To sum up, we have the following chain of implications:
    \begin{itemize}
        \item $\projectionof{\gt}$ satisfies (DF) in $\acommunicationmodel_2$,
        \item which is equivalent to $\projectionof{\gt}$ satisfies (DF') in $\acommunicationmodel_2$,
        \item which is equivalent to $\projectionof{\gt}$ satisfies (DF'') in $\acommunicationmodel_2$,
        \item which implies $\projectionof{\gt}$ satisfies (DF'') in $\acommunicationmodel_1$,
        \item which is equivalent to $\projectionof{\gt}$ satisfies (DF') in $\acommunicationmodel_1$,
        \item which is equivalent to $\projectionof{\gt}$ satisfies (DF) in $\acommunicationmodel_1$.
    \end{itemize}
    As a conclusion, $\gt$ is deadlock-free realisable in $\acommunicationmodel_1$.
\end{proof}

Since $\synchmodel$ itself is scheduler-insensitive, we have the following corollary  where $\acommunicationmodel_1=\synchmodel$.

\begin{cor}\label{cor:realisability-in-com-implies-realisability-in-synch}
    Assume $\executionsofmodel{\acommunicationmodel}\supseteq\executionsofmodel{\synchmodel}$. If a global type $\gt$ is deadlock-free realisable in $\acommunicationmodel$, then it is also deadlock-free realisable in $\synchmodel$.
\end{cor}

\begin{figure}[t]
    \centering
    \begin{tikzpicture}
    \node[draw, ellipse, minimum width=10cm, minimum height=6cm, align=center] at (0,4.5) {};
    \node[draw, ellipse, minimum width=8cm, minimum height=4cm, align=center] at (-1,4.5) {};
    \node[draw, ellipse, minimum width=8cm, minimum height=4cm, align=center] at (1,4.5) {};
    \node[draw, ellipse, minimum width=5.5cm, minimum height=3cm, align=center] at (0,4.5) {};
    \node[draw, ellipse, minimum width=3.5cm, minimum height=1.5cm, align=center] at (0,4.5) {};
    \node at (0,4.5) {$\bagmodel$-realisable};
    \node at (0,5.5) {$\ppmodel$-realisable};
    \node at (-4,4.5) {\begin{tabular}{c}$\causalmodel$\\realisable\end{tabular}};
    \node at (4,4.5) {\begin{tabular}{c}$\ppmodel$\\1-bounded\\realisable\end{tabular}};
    \node at (0,7) {$\synchmodel$-realisable};
\end{tikzpicture}
    \caption{Hierarchy of deadlock-free realisability for scheduler-insensitive communication models.} 
    \label{fig:realisability-hierarchy}
\end{figure}
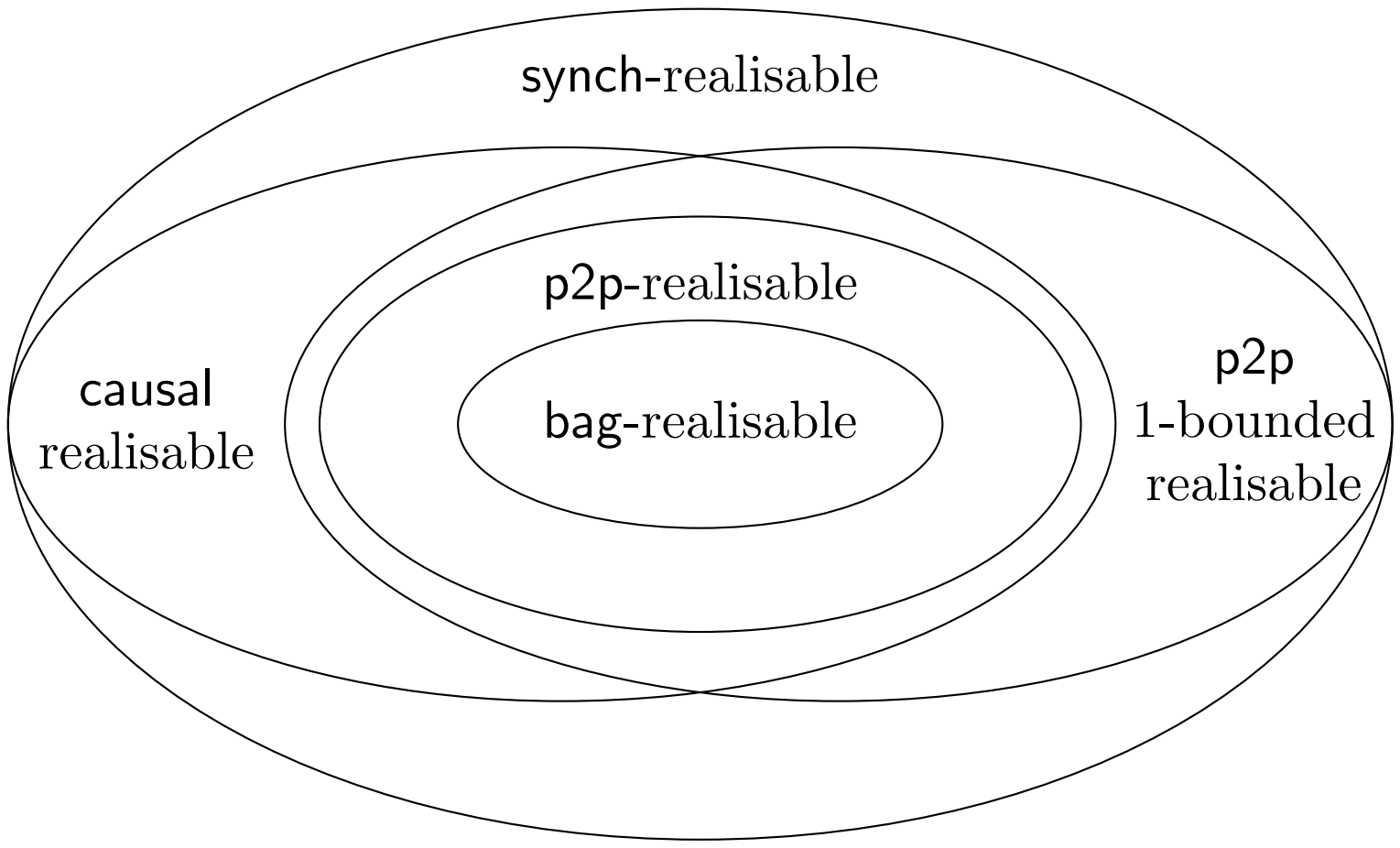

We conclude this section with a summary of the  main consequences of Theorem \ref{thm:monotonicity-of-deadlock-free-realisability}  on the main communication models considered in this work (see also Figure~\ref{fig:realisability-hierarchy}).

\begin{cor}\label{cor:realisability-hierarchy}
    Let $\gt$ be a global type.
    \begin{itemize}
        \item If $\gt$ is deadlock-free realisable in $\bagmodel$, then it is also deadlock-free realisable in $\ppmodel$.
        \item If $\gt$ is deadlock-free realisable in $\ppmodel$, then it is also deadlock-free realisable in $\causalmodel$. 
        \item If $\gt$ is deadlock-free realisable in $\causalmodel$, then it is also deadlock-free realisable in $\synchmodel$.
    \end{itemize}
\end{cor}

Finally, if a global type is deadlock-free realisable in $\ppmodel$ (with unbounded queues), then it is also deadlock-free realisable in any bounded version of $\ppmodel$.

The following examples show that the implications of the previous corollary are strict.

\begin{exa}
    The global types 
    $$
    \begin{array}{rcl}
        \gt_1 & = & \gtlabel{p}{q}{a};\ \gtlabel{p}{q}{a};\ \mathsf{end}
        \\
        \gt_2 & = & \gtlabel{p}{q}{a};\ \gtlabel{p}{q}{b};\ \mathsf{end}\quad + \quad \gtlabel{p}{q}{b};\ \gtlabel{p}{q}{a};\ \mathsf{end}
    \end{array}
    $$
    are deadlock-free realisable in $\ppmodel$, but not in $\bagmodel$.
\end{exa}

\begin{exa}
    The global type
    $$
    \begin{array}{rcl}
        \gt_3 & = & \gtlabel{p}{q}{a_1};\ \gtlabel{q}{r}{a_2};\ \gtlabel{p}{r}{b};\ \mathsf{end}
        \\ & + & \gtlabel{p}{r}{b};\ \gtlabel{p}{q}{a_1};\ \gtlabel{q}{r}{a_2};\ \mathsf{end}
        \\ & + & \gtlabel{p}{q}{a_1};\ \gtlabel{p}{r}{b};\ \gtlabel{q}{r}{a_2};\ \mathsf{end}
    \end{array}
    $$
    is deadlock-free realisable in $\causalmodel$, but not in 1-bounded $\ppmodel$.
    Indeed, $\gt_3$ covers all the orders in which $p$ may send $a_1$ and $b$ and $r$ may receive $a_2$ and $b$,
    except the one where $p$ sends $b$ first and $r$ receives $a_2$ first, which is excluded in $\causalmodel$
    ($b$ causally precedes $a_2$) but possible in $\ppmodel$, even 1-bounded (e.g., $!b\,!a_1\,?a_1\,!a_2\,?a_2\,?b$).
\end{exa}

\begin{exa}
    We claim that the global type
    $$
    \begin{array}{rcl}
        \gt_4 & = & 
        \gtlabel{p}{q}{m_1};\ \gtlabel{q}{r}{a_1};\ \gtlabel{q}{r}{a_2};\ \gtlabel{p}{q}{m_2};\ \gtlabel{p}{q}{m_3};\ \gtlabel{p}{r}{b_1};\ \gtlabel{p}{r}{b_2};\ \mathsf{end}
        \\ & + &         
        \gtlabel{p}{r}{b_1};\ \gtlabel{p}{r}{b_2};\ \gtlabel{p}{q}{m_1};\ \gtlabel{q}{r}{a_1};\ \gtlabel{q}{r}{a_2};\ 
        \gtlabel{p}{q}{m_2};\ \gtlabel{p}{q}{m_3};\ 
        \mathsf{end}
    \end{array}
    $$
    is deadlock-free realisable in 1-bounded $\ppmodel$ but not in $\causalmodel$. To see that it is not realisable in $\causalmodel$, observe that the execution
    $$
    e \quad =\quad !?m_1\ !m_2\ !m_3\ !?b_1\ !?b_2\ !?a_1\ !?a_2\ ?m_2\ ?m_3
    $$
    belongs to $\executionsof{\projectionof{\gt_4}}{\causalmodel}$,  but $\mscof{e}\not\in \existentialmsclanguageof{\gt_4}$ ($\mscof{e}$ is not even linearisable in $\synchmodel$).
    On the other hand, in the 1-bounded $\ppmodel$ communication model, every execution of $\projectionof{\gt_4}$ is of the form 
    $$
    \ldots ?a_1 \ldots !a_2 \ldots ?m_2 \ldots !m_3\ldots
    $$
    because of the 1-boundedness restriction. As a consequence,
    process $r$ never has the choice between receiving $a_1$ or $b_1$: 
    \begin{itemize}
        \item  if $p$ starts sending $m_1$ (first branch), then it sends $b_1$ after $m_3$, so $r$ already received $a_1$ and is aware that $p$ decided to take the first branch.

        \item if $p$ starts sending $b_1$ (second branch), then the execution is of the form 
        $!?b_1\ !b_2 \ldots$ and the sending of $a_1$ can only happen after the reception of $b_1$, so $r$ is aware that $p$ decided to take the second branch.
    \end{itemize} 
\end{exa}

\begin{exa}
    The global type 
    $$
    \gt_5 \quad = \quad \gtlabel{p_1}{q}{a};\ \gtlabel{p_2}{q}{a};\ \mathsf{end} \quad  + \quad  \gtlabel{p_1}{q}{b};\ \gtlabel{p_2}{q}{b};\ \mathsf{end}
    $$
    is deadlock-free realisable in $\synchmodel$, but not in $\causalmodel$ nor in 1-bounded $\ppmodel$.
\end{exa}

	

	\section{Decidability of Realisability}\label{sec:decidability-of-realisability}

Deadlock-free realisability in $\ppmodel$ is known to be undecidable for global types~\cite{DBLP:journals/tcs/Lohrey03}, and decidable for sender-driven choices~\cite{Stutz24-phd}.
In this section, we first reduce deadlock-free realisability in a scheduler-insensitive communication model to deadlock-free realisability in $\synchmodel$ plus three conditions on the projection (Section~\ref{sec:reduction-to-synch}), and then use this reduction to show that deadlock-free realisability in $\bagmodel$ is decidable for global types for which an explicit complement is given (Section~\ref{sec:decidability-bag}).
For $\ppmodel$ and $\causalmodel$, we leave open the decidability of condition~3 of the reduction (see the remark after Lemma~\ref{lem:regularity-of-prefixclosure}).

\subsection{Realisability in Scheduler-Insensitive Communication Models}\label{sec:reduction-to-synch}

According to Corollary~\ref{cor:realisability-in-com-implies-realisability-in-synch}, if a global type is realisable in a communication model $\acommunicationmodel$ that contains the synchronous communication model $\synchmodel$, then it is also realisable in $\synchmodel$.
The converse does not hold in general, as illustrated by Example~\ref{ex:pp-not-bag-realisable}.
However, we can establish the converse under some extra conditions on the projection of the global type in $\acommunicationmodel$.
In this section, we identify three additional necessary and sufficient conditions on the projection of $\gt$ in $\acommunicationmodel$ (Theorem~\ref{thm:main-theorem-realisability}) that ensure that a global type $\gt$ that is realisable in $\synchmodel$ is also realisable in $\acommunicationmodel$:
\begin{enumerate}
    \item every MSC of a partial execution of $\projectionof{\gt}$ is a prefix of a synchronous MSC
          (in particular, it is RSC~\cite{germerie-phd}, see Section~\ref{sec:decidability-bag}),
    \item $\projectionof{\gt}$ is orphan-free, and
    \item $\projectionof{\gt}$ is deadlock-free.
\end{enumerate}

\begin{thm}[Reduction to $\synchmodel$-implementability]
    \label{thm:main-theorem-realisability}
    Assume $\acommunicationmodel$ is a scheduler-insensitive communication model such that 
    $\executionsofmodel{\acommunicationmodel}\supseteq\executionsofmodel{\synchmodel}$.
    The global type $\gt$ is deadlock-free realisable in $\acommunicationmodel$
        if and only if the following four conditions hold:
        \begin{enumerate}
            \item $\mscsofcfsms{\projectionof{\acceptcompletion{\gt}}}{\acommunicationmodel}\subseteq\prefixclosureof{\mscsetofmodel{\synchmodel}}$
            \item $\projectionof{\gt}$ is orphan-free in $\acommunicationmodel$, 
            \item $\mscsofcfsms{\projectionof{\acceptcompletion{\gt}}}{\acommunicationmodel}\subseteq\prefixclosureof{\mscsofcfsms{\projectionof{\gt}}{\acommunicationmodel}}$, and 
            \item $\gt$ is deadlock-free realisable in $\synchmodel$.
        \end{enumerate}  
\end{thm}

\begin{proof}

Condition~1 is stated for the partial executions of $\projectionof{\gt}$, i.e. for $\projectionof{\acceptcompletion{\gt}}$. In presence of condition~3, it is equivalent to the weaker inclusion $\mscsofcfsms{\projectionof{\gt}}{\acommunicationmodel}\subseteq\prefixclosureof{\mscsetofmodel{\synchmodel}}$; the stronger form has the advantage of being closed under prefixes, which is what the decision procedure of Section~\ref{sec:decidability-bag} needs.

We show both sides in turn:
\begin{description}
    \item[$\Rightarrow$]
    We first show that the four conditions are necessary.
    Let $\gt$ be a $\acommunicationmodel$-realisable global type.
    \begin{enumerate}
        \item        
            By Condition~(DF) of Definition~\ref{def:realisability},
            $\projectionof{\gt}$ is deadlock-free in $\acommunicationmodel$.
            By Lemma~\ref{lem:df-as-msc-property}, and since $\projectionof{\acceptcompletion{\gt}}=\acceptcompletion{\projectionof{\gt}}$,
            $$
                \mscsofcfsms{\projectionof{\acceptcompletion{\gt}}}{\acommunicationmodel}\subseteq\prefixclosureof{\mscsofcfsms{\projectionof{\gt}}{\acommunicationmodel}}.
            $$
            By Condition~(CC) of Definition~\ref{def:realisability},
            $$
                \mscsofcfsms{\projectionof{\gt}}{\acommunicationmodel} = \existentialmsclanguageof{\gt} \subseteq \mscsetofmodel{\synchmodel}.
            $$
            Therefore $\mscsofcfsms{\projectionof{\acceptcompletion{\gt}}}{\acommunicationmodel}\subseteq\prefixclosureof{\mscsetofmodel{\synchmodel}}$.
   
        \item Let $e\in\executionsof{\projectionof{\gt}}{\acommunicationmodel}$;
        we show that $e$ is orphan-free.
        By Condition~(CC) of Definition~\ref{def:realisability},
        $\mscof{e}\in\existentialmsclanguageof{\gt}$, therefore
        $\mscof{e}$ is synchronous, and in particular orphan-free.
       
        \item $\mscsofcfsms{\projectionof{\acceptcompletion{\gt}}}{\acommunicationmodel}\subseteq\prefixclosureof{\mscsofcfsms{\projectionof{\gt}}{\acommunicationmodel}}$ 
            by Condition~(DF) of Definition~\ref{def:realisability} and Lemma~\ref{lem:df-as-msc-property}.

        \item  Follows from Corollary~\ref{cor:realisability-in-com-implies-realisability-in-synch}.
    \end{enumerate}
\item[$\Leftarrow$]    Next we  show that the four conditions are sufficient.
    Let $\gt$ be a global type that verifies the four conditions.
    We prove that $\gt$ is $\acommunicationmodel$-realisable as it satisfies the two conditions of Definition~\ref{def:realisability}.
    \begin{description}
        \item[Condition~(CC)]
          By Proposition~\ref{prop:msc-version-of-cond1-of-realizability},
          we show that 
          $$
          \mscsofcfsms{\projectionof{\gt}}{\acommunicationmodel} \subseteq \existentialmsclanguageof{\gt}.
          $$
          Let $\msc\in\mscsofcfsms{\projectionof{\gt}}{\acommunicationmodel}$.
          Since $\mscsofcfsms{\projectionof{\gt}}{\acommunicationmodel}\subseteq\mscsofcfsms{\projectionof{\acceptcompletion{\gt}}}{\acommunicationmodel}$,
          Condition~1 of Theorem~\ref{thm:main-theorem-realisability} implies that $\msc$ is a prefix of a synchronous MSC;
          by Condition~2, $\msc$ is moreover orphan-free, hence $\msc$ is synchronous.
          Since $\executionsofmodel{\synchmodel}\subseteq\executionsofmodel{\acommunicationmodel}$, we get
          $$
            \mscsofcfsms{\projectionof{\gt}}{\acommunicationmodel} = \mscsofcfsms{\projectionof{\gt}}{\synchmodel}
          $$
          and by Condition~4 of Theorem~\ref{thm:main-theorem-realisability} and Proposition~\ref{prop:msc-version-of-cond1-of-realizability},
          we have that  
          $$
            \mscsofcfsms{\projectionof{\gt}}{\synchmodel} \subseteq \existentialmsclanguageof{\gt}
          $$
          which concludes the proof of Condition~(CC).
          \item[Condition~(DF)]
        follows from Lemma~\ref{lem:df-as-msc-property},
        Condition~(CC) established above, and Condition~3 of Theorem~\ref{thm:main-theorem-realisability}. \qedhere
    \end{description}
\end{description}
\end{proof}

\subsection{Decidability in $\bagmodel$ for Complementable Global Types}\label{sec:decidability-bag}

We now show that deadlock-free realisability in $\bagmodel$ is decidable for global types for which an explicit complement is given.
By Theorem~\ref{thm:main-theorem-realisability}, it suffices to decide its four conditions; we focus on condition~3, which is the most involved.
The decision procedure works on RSC executions, which we first recall.

Following Germerie~\cite{germerie-phd}, we say that an execution $e$ is realisable with synchronous communications (RSC) if all messages that are sent in $e$ are either orphan or immediately received.
\begin{defi}[RSC executions and MSCs]\label{def:rsc-execution}
    An execution $e=(w,\source)$ is RSC if
    for all $r\in\receiveeventsof{e}$, $\source(r)=r-1$;  an MSC $M$ is RSC if it admits
an RSC linearisation.
\end{defi} 

 We write $\executionsofmodel{\rscmodel}$ and $\mscsetofmodel{\rscmodel}$ for the sets of RSC executions and MSCs respectively. Every prefix of a synchronous MSC is an RSC MSC; the converse does not hold: $\send{p}{q}{a}\,\send{q}{p}{c}\,\recv{q}{p}{c}$, with $a$ unmatched, is RSC, but it is not a prefix of a synchronous MSC. Note also that if the execution $e=(w,\source)$ is RSC, then there is no ambiguity in identifying $e$ with $w$, since $\source$ is uniquely determined.

\begin{defi}[RegSC set of executions]\label{def:regsc-set}
    A set of RSC executions $\executionsofmodel{}\subseteq \executionsofmodel{\rscmodel}$ is \emph{RegSC} if there is a NFA $\A_{\executionsofmodel{}}$ such that
    $
    \languageofnfa{\A_{\executionsofmodel{}}}\cap\executionsofmodel{\rscmodel}=\executionsofmodel{}.
    $
    By extension, a communication model $\acommunicationmodel$ is \emph{RegSC} if $\executionsofmodel{\acommunicationmodel}\cap\executionsofmodel{\rscmodel}$ is RegSC.
\end{defi}

\begin{lem}
    \label{lem:regularity-of-mscsofcfsms}
    Let $\cfsms$ be a system of CFSMs. Then $\executionsof{\cfsms}{\bagmodel}\cap\executionsofmodel{\rscmodel}$ is RegSC.
\end{lem}

\begin{proof}
    Assume $\cfsms=(\A_p)_{p\in\Procs}$, with
    $\A_p=(Q_p,q_{0,p},F_p,\delta_p)$. Let $\shuffleof{\cfsms}$
    denote the shuffle product of all $\A_p$'s, i.e.,
    $\shuffleof{\cfsms}=(Q,q_0,F,\delta)$, where
    $Q=\Pi_{p\in\Procs} Q_p$, $q_0=(q_{0,p})_{p\in\Procs}$, 
    $F=\Pi_{p\in\Procs} F_p$, and
    $\delta$ is defined as follows:
    $$            
        \delta \quad = \quad \bigcup_{a\in\Act\cup\{\varepsilon\}} \Big\{
        \big((q_p)_{p\in\Procs},a,(q'_p)_{p\in\Procs}\big) \mid \exists p\in\Procs, (q_p,a,q'_p)\in\delta_p \mbox{ and } \forall r\neq p, q_r=q_r'
        \Big\}
    $$
    The automaton $\shuffleof{\cfsms}$ accepts a sequence of actions $e$ if and only if
    for all $p\in\Procs$, $\projofon{e}{p}\in\languageofnfa{\A_p}$.
    In particular, when $e\in\executionsofmodel{\rscmodel}$, it is equivalent to say that
    $e\in\executionsof{\cfsms}{\bagmodel}$ (see Definition~\ref{def:executions-of-cfsms}).
\end{proof}

The prefix closure of a RegSC set of RSC MSCs is not RegSC in general (see the remark after Lemma~\ref{lem:regularity-of-prefixclosure}). It is, however, for the MSCs of a system of CFSMs in $\bagmodel$.
\begin{lem}
    \label{lem:regularity-of-prefixclosure}
    Let $\cfsms$ be a system of CFSMs. Then the set
    $\{e\in\executionsofmodel{\rscmodel}\mid \mscof{e}\in\prefixclosureof{\mscsofcfsms{\cfsms}{\bagmodel}}\}$
    is RegSC, and an NFA recognising it can be computed from $\cfsms$.
\end{lem}

\begin{proof}
    Let $\cfsms=(\A_p)_{p\in\Procs}$ with $\A_p=(Q_p,q_{0,p},F_p,\delta_p)$, and let
    $Q=\Pi_{p\in\Procs}Q_p$ and $F=\Pi_{p\in\Procs}F_p$.
    Let $X=\Procs\times\Procs\times\Msg$ be the finite set of message types; the type of
    $\send{p}{q}{m}$ and of $\recv{p}{q}{m}$ is $(p,q,m)$.
    For an execution $e$, let $\mathit{or}(e)\in\N^X$ count, for each type, the unmatched send events of $e$,
    and let $\mathit{Reach}(e)\subseteq Q$ be the set of tuples $(q_p)_{p\in\Procs}$ such that, for all $p$,
    $\A_p$ has a run from $q_{0,p}$ to $q_p$ on $\projofon{e}{p}$.

    A configuration is a pair $(\vec q,\mu)\in Q\times\N^X$: the local states and the multiset of pending messages.
    The bag semantics of $\cfsms$ is the following transition system on configurations
    (a vector addition system with states):
    $(\vec q,\mu)\xrightarrow{\send{p}{r}{m}}(\vec q\,',\mu+\mathbf{1}_{(p,r,m)})$ if
    $(q_p,\send{p}{r}{m},q'_p)\in\delta_p$ and $q'_s=q_s$ for $s\neq p$;
    $(\vec q,\mu)\xrightarrow{\recv{p}{r}{m}}(\vec q\,',\mu-\mathbf{1}_{(p,r,m)})$ if
    $\mu(p,r,m)\geq 1$, $(q_r,\recv{p}{r}{m},q'_r)\in\delta_r$ and $q'_s=q_s$ for $s\neq r$;
    and $\varepsilon$-transitions of some $\A_p$ change $q_p$ only.
    Let $\mathit{Good}$ be the set of configurations from which a configuration in $F\times\N^X$ is reachable.

    Next we show that \emph{ for every execution $e$, $\mscof{e}\in\prefixclosureof{\mscsofcfsms{\cfsms}{\bagmodel}}$
    if and only if $(\vec q,\mathit{or}(e))\in\mathit{Good}$ for some $\vec q\in\mathit{Reach}(e)$.}
    ($\Leftarrow$) Let $v$ be the word of actions along a path from $(\vec q,\mathit{or}(e))$ to $F\times\N^X$.
    Extend $e$ with the actions of $v$, matching each receive of type $x$ with any send of type $x$ that is
    unmatched at that point, either an unmatched send of $e$ or an earlier send of $v$;
    the counter of $x$ is exactly the number of such sends, so one exists.
    The result $e\cdot t$ is an execution, hence a $\bagmodel$ execution, and for all $p$,
    $\projofon{e\cdot t}{p}=\projofon{e}{p}\cdot\projofon{v}{p}$ is accepted by $\A_p$.
    So $\mscof{e\cdot t}\in\mscsofcfsms{\cfsms}{\bagmodel}$, and $\mscof{e}\prefixorder\mscof{e\cdot t}$.
    ($\Rightarrow$) Let $\mscof{e}\prefixorder\mscof{e'}$ with $e'\in\executionsof{\cfsms}{\bagmodel}$.
    Appending to $e$ the events of $\mscof{e'}$ that are not in $\mscof{e}$, in the order of $e'$,
    gives an execution $e\cdot t$ with $\mscof{e\cdot t}=\mscof{e'}$, since $\mscof{e}$ is downward closed;
    it is a $\bagmodel$ execution, and $e\cdot t\in\executionsof{\cfsms}{\bagmodel}$ since membership only depends on the MSC.
    Fix accepting runs of the $\A_p$'s on the $\projofon{e\cdot t}{p}$'s and let $\vec q$ be the tuple of states they reach
    after $\projofon{e}{p}$; then $\vec q\in\mathit{Reach}(e)$.
    Each receive of $t$ is matched with a send that is unmatched at that point
    (an unmatched send of $e$, since sources are injective, or an earlier send of $t$), so
    the actions of $t$ label a path from $(\vec q,\mathit{or}(e))$ to $F\times\N^X$.

   It is easy to see that  $\mathit{Good}$ is upward closed: if $(\vec q,\mu)\in\mathit{Good}$ and $\mu\leq\mu'$, then
    $(\vec q,\mu')\in\mathit{Good}$. Indeed the same path can be followed from $(\vec q,\mu')$: pending messages never
    disable a transition in $\bagmodel$.

Finally,  one can compute $K\in\N$ such that, for all $\vec q$ and $\mu$,
    $(\vec q,\mu)\in\mathit{Good}$ iff $(\vec q,\lfloor\mu\rfloor_K)\in\mathit{Good}$,
    where $\lfloor\mu\rfloor_K(x)=\min(\mu(x),K)$.
   As $\mathit{Good}$ is upward closed and by Dickson's lemma, $\mathit{Good}$ is a finite union of sets $\{\vec q\}\times(b+\N^X)$, and such a
    finite basis is computed by the backward coverability algorithm for well-structured transition
    systems~\cite{DBLP:conf/lics/AbdullaCJT96,DBLP:journals/tcs/FinkelS01}, since $\mathit{Good}$ is the set of
    configurations from which the upward-closed set $F\times\N^X$ is coverable.
    Let $K$ be the largest coordinate of a basis element. If $\mu\geq b$ for a basis element $b$, then
    $\lfloor\mu\rfloor_K\geq b$ since $b\leq K$; the converse follows from the upward closure since $\lfloor\mu\rfloor_K\leq\mu$.
    In particular, membership in $\mathit{Good}$ of a configuration $(\vec q,c)$ with $c\in\{0,\dots,K\}^X$ is decidable.

    Let $\A'=(Q',q_0',F',\delta')$ with
    $Q'=Q\times\{0,\dots,K\}^X\times(\Act\cup\{\varepsilon\})$, $q_0'=((q_{0,p})_{p},\vec 0,\varepsilon)$,
    $F'=\{(\vec q,c,\varepsilon)\mid(\vec q,c)\in\mathit{Good}\}$, and the following transitions, where
    $c\oplus x$ adds $1$ to $c(x)$ if $c(x)<K$ and is $c$ otherwise:
    $$
    \begin{array}{rcl}
        \delta' & \eqdef & \Big\{
            \big((\vec q,c,\varepsilon),\send{p}{r}{m},(\vec q\,',c,\send{p}{r}{m})\big) \mid (q_p,\send{p}{r}{m},q'_p)\in \delta_p,\ q'_s=q_s \text{ for } s\neq p
        \Big\} \\[.7em]
        & \cup &
        \Big\{
            \big((\vec q,c,\varepsilon),\send{p}{r}{m},(\vec q\,',c\oplus(p,r,m),\varepsilon)\big) \mid (q_p,\send{p}{r}{m},q'_p)\in \delta_p,\ q'_s=q_s \text{ for } s\neq p
        \Big\} \\[.7em]
        & \cup &
        \Big\{
            \big((\vec q,c,\send{p}{r}{m}),\recv{p}{r}{m},(\vec q\,',c,\varepsilon)\big) \mid (q_r,\recv{p}{r}{m},q'_r)\in \delta_r,\ q'_s=q_s \text{ for } s\neq r
        \Big\} \\[.7em]
        & \cup &
        \Big\{
            \big((\vec q,c,\ell),\varepsilon,(\vec q\,',c,\ell)\big) \mid (q_p,\varepsilon,q'_p)\in \delta_p,\ q'_s=q_s \text{ for } s\neq p
        \Big\}
    \end{array}
    $$
    On a send, $\A'$ guesses whether it is immediately followed by its receive (first set) or unmatched (second set).
    On an RSC execution $e$, a wrong guess blocks the run: a receive can only be read right after the send it guesses
    to be matched, and an accepting state has no pending guess.
    So the accepting runs of $\A'$ on $e$ are exactly those that make the right guesses, and they end in the states
    $(\vec q,\lfloor\mathit{or}(e)\rfloor_K,\varepsilon)$ with $\vec q\in\mathit{Reach}(e)$.
    Hence for what proved above, we can conclude $e\in\languageofnfa{\A'}$ iff $\mscof{e}\in\prefixclosureof{\mscsofcfsms{\cfsms}{\bagmodel}}$.
\end{proof}

\paragraph{Remark (prefix closures in $\ppmodel$ and $\causalmodel$).}\label{rem:prefix-closure-not-regsc}
    The restriction to $\bagmodel$ in Lemma~\ref{lem:regularity-of-prefixclosure} is needed.
    Consider, in $\ppmodel$, the global type
    $\gt=(\gtlabel{p_1}{q}{a}\,;\gtlabel{p_2}{q}{b})^*\,;\gtlabel{p_1}{r}{\mathit{stop}}\,;\gtlabel{p_2}{q}{\mathit{end}}$, and the RSC executions
    $w(n,k)=(\send{p_1}{q}{a})^n\,\send{p_1}{r}{\mathit{stop}}\,\recv{p_1}{r}{\mathit{stop}}\,(\send{p_2}{q}{b})^k\,\send{p_2}{q}{\mathit{end}}$.
    Then $\mscof{w(n,k)}\in\prefixclosureof{\mscsofcfsms{\projectionof{\gt}}{\ppmodel}}$ iff $n\geq k$:
    by FIFO, $q$ must receive the $k$ messages $b$ before $\mathit{end}$, and it alternates receptions of $a$ and $b$.
    Since $\{w(n,k)\mid n\geq k\}$ is not regular, the prefix closure is not RegSC, although
    $\{e\in\executionsofmodel{\rscmodel}\mid\mscof{e}\in\mscsofcfsms{\projectionof{\gt}}{\ppmodel}\}$ is RegSC.
    The same argument applies to $\causalmodel$. In $\bagmodel$, $q$ can receive $\mathit{end}$ first and leave the messages $b$ unmatched:
    in this model a pending message never disables a transition, which is the key property (Claim~2) in the proof of Lemma~\ref{lem:regularity-of-prefixclosure}.

    Note also that the prefix closure cannot be recognised by an automaton that only deletes, process by process, a suffix of the
    actions of an RSC execution of $\mscsofcfsms{\cfsms}{\bagmodel}$, as this does not reorder events.
    For $\gt=\gtlabel{q}{r}{b}\,;\gtlabel{p}{q}{a}$, the only RSC linearisation of the MSC of $\projectionof{\gt}$ is
    $\send{q}{r}{b}\,\recv{q}{r}{b}\,\send{p}{q}{a}\,\recv{p}{q}{a}$, while
    $\send{p}{q}{a}\,\send{q}{r}{b}\,\recv{q}{r}{b}$ is an RSC linearisation of one of its prefixes in which $\send{p}{q}{a}$ comes first.

\paragraph{Complements and realisability in $\synchmodel$.}
Condition~4 of Theorem~\ref{thm:main-theorem-realisability} is decidable when a complement of the global type is given.
A global type $\comp{\gt}$ is a \emph{complement} of $\gt$ if
$\existentialmsclanguageof{\comp{\gt}}=\mscsetofmodel{\synchmodel}\setminus\existentialmsclanguageof{\gt}$, and $\gt$ is \emph{complementable} if it has a complement. See \cite{DGLP25} for a discussion of complementability and a procedure to compute  complements for some classes  of  global types.

\begin{prop}\label{prop:decidability-of-implementability-in-synch}
    Given a global type $\gt$ and a complement $\comp{\gt}$ of $\gt$, it is decidable whether $\gt$ is deadlock-free realisable in $\synchmodel$.
\end{prop}

\begin{proof}
    A synchronous execution of $\projectionof{\gt}$ is a sequence of arrows, accepted by the synchronous product of the CFSMs of $\projectionof{\gt}$, an NFA over arrows whose language is closed under the commutation of independent arrows.
    By Proposition~\ref{prop:msc-version-of-cond1-of-realizability}, condition~(CC) of Definition~\ref{def:realisability} is equivalent to $\mscsofcfsms{\projectionof{\gt}}{\synchmodel}\cap\existentialmsclanguageof{\comp{\gt}}=\emptyset$, that is, to the emptiness of the product of this NFA with $\comp{\gt}$.
    Condition~(DF) is the inclusion of the language of the synchronous product of the CFSMs of $\acceptcompletion{\projectionof{\gt}}$ into the prefix closure of the language of the synchronous product of the CFSMs of $\projectionof{\gt}$, an inclusion of regular languages.
\end{proof}

We can now prove that, for $\acommunicationmodel=\bagmodel$, condition~3 of Theorem~\ref{thm:main-theorem-realisability} is decidable provided that the considered global type satisfies condition~1 of Theorem~\ref{thm:main-theorem-realisability}.

\begin{lem}
    \label{lem:decidability-of-condition-3}
    Given a global type G such that $\mscsofcfsms{\projectionof{\acceptcompletion{\gt}}}{\bagmodel}\subseteq\prefixclosureof{\mscsetofmodel{\synchmodel}}$, it is decidable whether $$\mscsofcfsms{\projectionof{\acceptcompletion{\gt}}}{\bagmodel}\subseteq\prefixclosureof{\mscsofcfsms{\projectionof{\gt}}{\bagmodel}}.$$
\end{lem}

\begin{proof}
    By hypothesis (condition~1 of Theorem~\ref{thm:main-theorem-realisability}),
    $\mscsofcfsms{\projectionof{\acceptcompletion{\gt}}}{\bagmodel}\subseteq\prefixclosureof{\mscsetofmodel{\synchmodel}}$,
    so every MSC of $\mscsofcfsms{\projectionof{\acceptcompletion{\gt}}}{\bagmodel}$ is RSC.
    By Lemmas~\ref{lem:regularity-of-mscsofcfsms} and~\ref{lem:regularity-of-prefixclosure}, there are NFAs $\A_1,\A_2$ such that
    $$
    \begin{array}{rcl}
    \languageofnfa{\A_1}\cap\executionsofmodel{\rscmodel} & = & \{e\in\executionsofmodel{\rscmodel}\mid \mscof{e} \in \mscsofcfsms{\projectionof{\acceptcompletion{\gt}}}{\bagmodel}\} \\
    \languageofnfa{\A_2}\cap\executionsofmodel{\rscmodel} & = & \{e\in\executionsofmodel{\rscmodel}\mid \mscof{e} \in \prefixclosureof{\mscsofcfsms{\projectionof{\gt}}{\bagmodel}}\}.
    \end{array}
    $$
    (For $\A_1$, note that membership in $\executionsof{\projectionof{\acceptcompletion{\gt}}}{\bagmodel}$ only depends on the MSC.)
    Then condition~3 of Theorem~\ref{thm:main-theorem-realisability} holds if and only if
    $\languageofnfa{\A_1}\cap\executionsofmodel{\rscmodel}\subseteq\languageofnfa{\A_2}$.
    The direction ($\Rightarrow$) is immediate. For ($\Leftarrow$), every
    $\msc\in\mscsofcfsms{\projectionof{\acceptcompletion{\gt}}}{\bagmodel}$ is RSC, so it has an RSC linearisation $e$;
    then $e\in\languageofnfa{\A_1}\cap\executionsofmodel{\rscmodel}$, hence $e\in\languageofnfa{\A_2}$, and
    $\msc=\mscof{e}\in\prefixclosureof{\mscsofcfsms{\projectionof{\gt}}{\bagmodel}}$.
    Since $\executionsofmodel{\rscmodel}$ is regular and language inclusion for NFAs is decidable, condition~3 is decidable.
\end{proof}

From these results we get a decision procedure for deadlock-free realisability in asynchronous communication models.

\begin{thm}\label{thm:decidability-of-implementability-in-p2p}
   
   Given a complementable global type $\gt$ and a complement $\comp{\gt}$, it is decidable whether $\gt$ is deadlock-free realisable in $\bagmodel$.
\end{thm}

\subsection{Decidability in Bounded Communication Models}\label{sec:decidability-bounded}

We now consider the bounded communication models with channels of size one, $\ppmodel[1]$ and $\bagmodel[1]$.
In a $1$-bounded execution, a send on a channel $(p,q)$ can only occur when no message is pending on $(p,q)$, so messages on a channel are received in the order in which they are sent: $\executionsofmodel{\ppmodel[1]}=\executionsofmodel{\bagmodel[1]}$, and we only discuss $\ppmodel[1]$.
This model contains $\executionsofmodel{\synchmodel}$ and is scheduler-insensitive (Proposition~\ref{prop:bounded-scheduler-insensitive}), so Theorem~\ref{thm:main-theorem-realisability} applies, and it suffices to decide its four conditions.
Condition~4 is decidable by Proposition~\ref{prop:decidability-of-implementability-in-synch}.
Contrary to $\bagmodel$, conditions~2 and~3 do not need the RSC executions, because $1$-bounded executions are a regular language.

\begin{lem}\label{lem:bounded-executions-regular}
    A $1$-bounded execution $e=(w,\source)$ is determined by its sequence of actions $w$, and there is an NFA $\A_{\ppmodel[1]}$ such that
    $\languageofnfa{\A_{\ppmodel[1]}}=\{w\mid (w,\source)\in\executionsofmodel{\ppmodel[1]}\}$.
\end{lem}

\begin{proof}
    In a $1$-bounded execution, each receive on a channel $(p,q)$ is matched with the only message pending on $(p,q)$, which determines $\source$.
    The automaton $\A_{\ppmodel[1]}$ stores, for each channel, the pending message if any: its states are the functions from $\Procs\times\Procs$ to $\Msg\cup\{\bot\}$; a send $\send{p}{q}{m}$ is allowed if the channel $(p,q)$ is empty and stores $m$ in it, and a receive $\recv{p}{q}{m}$ is allowed if $m$ is pending on $(p,q)$ and empties the channel.
\end{proof}

\begin{lem}\label{lem:bounded-condition-2}
    It is decidable whether $\projectionof{\gt}$ is orphan-free in $\ppmodel[1]$ (condition~2 of Theorem~\ref{thm:main-theorem-realisability}).
\end{lem}

\begin{proof}
    A $1$-bounded execution is orphan-free if and only if the state reached by $\A_{\ppmodel[1]}$ after reading it maps every channel to $\bot$.
    Let $\A_\emptyset$ be the automaton $\A_{\ppmodel[1]}$ in which this state is the only accepting state.
    Then condition~2 holds if and only if $\languageofnfa{\A_{\ppmodel[1]}\otimes\shuffleof{\projectionof{\gt}}}\subseteq\languageofnfa{\A_\emptyset}$.
\end{proof}

\begin{lem}\label{lem:bounded-condition-3}
    In $\ppmodel[1]$, condition~3 of Theorem~\ref{thm:main-theorem-realisability} holds if and only if $\projectionof{\gt}$ is deadlock-free in $\ppmodel[1]$. Consequently, condition~3 is decidable in $\ppmodel[1]$, for all global types.
\end{lem}

\begin{proof}
    Deadlock-freedom implies condition~3 of Theorem~\ref{thm:main-theorem-realisability} (Lemma~\ref{lem:df-as-msc-property}). Conversely, let $e\in\executionsof{\acceptcompletion{\projectionof{\gt}}}{\ppmodel[1]}$; by condition~3 there is $e'\in\executionsof{\projectionof{\gt}}{\ppmodel[1]}$ such that $\mscof{e}\prefixorder\mscof{e'}$.
    Let $e\cdot t$ be obtained by appending to $e$ the events of $\mscof{e'}$ that are not in $\mscof{e}$, in the order of $e'$.
    Then $\mscof{e\cdot t}=\mscof{e'}$, so $e\cdot t$ is accepting, and $e\cdot t$ is $1$-bounded:
    if $s_1$ and $s_2$ are two sends on the same channel with $s_1$ before $s_2$ and $s_2$ in $t$, then the receive of $s_1$ occurs before $s_2$ in $e'$, since $e'$ is $1$-bounded; it is therefore either in $e$, or in $t$ before $s_2$.
    So $\projectionof{\gt}$ is deadlock-free.
    By Lemma~\ref{lem:bounded-executions-regular}, deadlock-freedom is then the inclusion
    $\languageofnfa{\A_{\ppmodel[1]}\otimes\shuffleof{\acceptcompletion{\projectionof{\gt}}}}\subseteq\prefixclosureof{\languageofnfa{\A_{\ppmodel[1]}\otimes\shuffleof{\projectionof{\gt}}}}$ of regular languages.
\end{proof}

\begin{lem}\label{lem:bounded-condition-1}
    It is decidable whether $\mscsofcfsms{\projectionof{\acceptcompletion{\gt}}}{\ppmodel[1]}\subseteq\prefixclosureof{\mscsetofmodel{\synchmodel}}$ (condition~1 of Theorem~\ref{thm:main-theorem-realisability}).
\end{lem}

\begin{proof}
    For an MSO sentence $\varphi$ over MSCs, the set of $1$-bounded linearisations of the MSCs satisfying $\varphi$ is an effectively computable regular language~\cite{DBLP:journals/iandc/GenestKM06,DBLP:journals/iandc/HenriksenMKST05}.
    The set $\prefixclosureof{\mscsetofmodel{\synchmodel}}$ is MSO-definable: an MSC is a prefix of a synchronous MSC if and only if its conflict graph~\cite{DBLP:conf/concur/BolligGFLLS21}, extended with an edge from every message involving $q$ to every unmatched send to $q$, is acyclic.
    Condition~1 is then an inclusion of regular languages, by Lemma~\ref{lem:bounded-executions-regular}.
\end{proof}

\begin{thm}\label{thm:decidability-of-realisability-in-bounded}
    Given a complementable global type $\gt$ and a complement $\comp{\gt}$, it is decidable whether $\gt$ is deadlock-free realisable in $\ppmodel[1]$, equivalently in $\bagmodel[1]$.
\end{thm}

\begin{proof}
    By Theorem~\ref{thm:main-theorem-realisability}, Proposition~\ref{prop:decidability-of-implementability-in-synch}, and Lemmas~\ref{lem:bounded-condition-2}, \ref{lem:bounded-condition-3} and~\ref{lem:bounded-condition-1}.
\end{proof}


	\section{Concluding Remarks} \label{sec:concl}	

In this paper, we investigated the behaviour of realisability  of MPSTs across several synchronous and asynchronous communication models, including causally ordered ($\causalmodel$), peer-to-peer ordered ($\ppmodel$), or unordered ($\bagmodel$). Figure~\ref{fig:realisability-hierarchy} summarises our findings, highlighting the relationship between realisability in these models.

This paper represents a step towards a parametric framework for realisability checking, with potential applicability across diverse communication models. Throughout the paper, we have made a deliberate effort to explicitly state the hypotheses (related to the communication model) under which our theorems hold. 
A particularly critical assumption is that the communication models in question must be scheduler-insensitive (see Definition \ref{def:scheduler-insensitive-model}). In particular,  communication models such as mailbox or bus lack this property.
The next step in our research agenda is to explore  realisability checking for scheduler-insensitive communication models and study how to relax this assumption to study non-scheduler-insensitive ones.

\subsection{Related works}
We conclude with a brief excursus on related work. 
Realisability (called \emph{safe} realisability) was first studied by Alur, Etessami and Yannakakis~\cite{10.1145/337180.337215,DBLP:journals/tcs/AlurEY05} for message sequence graphs. In~\cite{10.1145/337180.337215}, the authors briefly discuss parametricity in the communication architecture of their framework, with 3 conditions imposed on the considered MSCs, but the details of their claims are hard to infer from the paper, and they seem to miss communication models like mailbox or bus.
More recently, Li and Wies~\cite{DBLP:journals/pacmpl/LiW26} explored how their notion of implementability for \emph{sender-driven} multiparty session types is impacted by the communication architecture. They formulate a fully parametric characterisation of implementability and implement a decision procedure in the SPROUT tool~\cite{DBLP:conf/cav/LiSWZ25} for a few instances of communication models. 
First, their notion of implementability subtly differs from realisability with respect to infinite traces; second, they only consider sender-driven global types; third, their framework does not capture bounded architectures; fourth, they do not reason on MSCs, which has the consequence that the global type $\gt=\gtlabel{p}{q}{m};\ \gtlabel{p}{q}{m};\ \mathsf{end}$ of Example~\ref{ex:pp-not-bag-realisable} is implementable in bag in their setting.

Comprehensive surveys on MPSTs are available in \cite{Coppo2015, DBLP:conf/icdcit/YoshidaG20}.
It is noteworthy that in the standard MPST literature, realisability—often referred to as implementability—is typically addressed through syntactic restrictions on global types. In most cases, a global type is  implementable if a projection function exists. These syntactic constraints, along with the existence of the projection, imply that the global type is sender-driven, thus placing it within one of the complementable classes discussed in~\cite{DGLP25}.
In contrast, a recent paper by Scalas and Yoshida~\cite{DBLP:journals/pacmpl/ScalasY19} offers a novel perspective. Their approach emphasises session fidelity and deliberately abandons syntactic restrictions on session types. Instead, they adopt semantic criteria—validated through model checking—to establish implementability, marking a significant shift from the conventional syntactic paradigm or our approach.
Although the comparison is difficult as the underlying models are substantially different, it is worth mentioning~\cite{10.1145/3678232.3678245} that discusses projectability in the context of synchronous MPST. 

The connection between communicating automata and behavioural types was 
first explored by Villard~\cite{villard-phd} for the binary case and Deniélou and Yoshida~\cite{DBLP:conf/esop/DenielouY12} for MPSTs. The connection between MPST and HMSCs was initiated by Stutz~\emph{et al.}~\cite{DBLP:conf/ecoop/Stutz23,Stutz24-phd}.
In this work, we push these connections much further, in the sense that (1) we view MPST as the subclass of HMSCs restricted to synchronous MSCs, and (2) we provide a semantics of global types based on languages of MSCs. This MSC-based semantics of MPST has the appealing property that it is agnostic of the communication model. This semantics plays a pivotal role in our more traditional execution-based semantics of MPST
(Def~\ref{def:global-type-language}), as it puts the communication model parameter at the right place, namely the linearisations of MSCs that should be considered. 

In~\cite{DBLP:conf/cav/LiSWZ23,DBLP:conf/ecoop/Stutz23}, the authors revisited
the theory of MPST projections through the lens of implementability (a slight variant of realisability),
and step by step managed to improve the complexity of the decision procedure for implementability from EXPSPACE to PSPACE and more recently NP~\cite{DBLP:journals/pacmpl/LiSWZ25}. Although implementability and deadlock-free realisability are not the same problem, it would be interesting to explore how some of the ideas behind the optimisations they introduced can be adapted to either global types that are not sender-driven or communication models beyond $\ppmodel$. 
For instance, two criteria, called \emph{send validity} and \emph{receive validity}, were introduced in~\cite{DBLP:conf/ecoop/Stutz23}; the second criterion, receive validity,
seems strongly justified by the choice of $\ppmodel$ as the communication model, and it is unsound for
other communication models, but it might be interesting to identify variants of these criteria for other communication models beyond $\ppmodel$.
 
Deadlock-free realisability was introduced by Alur et al.~\cite{DBLP:journals/tcs/AlurEY05} under the name of safe realisability. We picked a slightly different name
as the two notions only coincide for scheduler-invariant communication models. Indeed, Alur et al. defined deadlock-freedom as an MSC property, whereas we defined it at the level of executions (see Definition~\ref{def:deadlock-free}). It is worth noting that, for non-scheduler-invariant communication models (for instance $\mbmodel$), there are some systems $\cfsms$ that are deadlocked according to Definition~\ref{def:deadlock-free} but not according to the definition of Alur~\emph{et al.}. Their definition of deadlock-freedom indeed
says that any partial MSC of the system can be extended to an accepting MSC, possibly reordering some unmatched sends, i.e.
$
\msclanguageof{\acceptcompletion{\cfsms}}{\mbmodel}\subseteq\prefixclosureof{\msclanguageof{\cfsms}{\mbmodel}}$.

Alur et al.~\cite{DBLP:journals/tcs/AlurEY05} showed that weak realisability (i.e., condition~(CC) of Def~\ref{def:realisability}) is undecidable for HMSCs, and 
Lohrey~\cite{DBLP:journals/tcs/Lohrey03} extended their result to safe realisability. The HMSCs they use in their proof are global types (they only describe synchronous MSC languages), which shows that deadlock-free realisability is undecidable for global types in $\ppmodel$. Even more, Lohrey's proof suggests that deadlock-free realisability might be undecidable even in $\synchmodel$ for 5 processes. It is remarkable that, although these results are more than 20 years old, some grey areas remain on the exact number of processes needed for undecidability, or on the extent to which they depend on the asynchrony of the communication model. 

Mazurkiewicz traces~\cite{DBLP:books/ws/95/DR1995} are words over partially commutative alphabets. Synchronous MSCs (but not asynchronous ones) can be seen as Mazurkiewicz traces over the alphabet $\Arrows$ of arrows. Regular trace languages are the ones recognised by commutation-closed finite automata, i.e., automata whose language is closed under the commutation of independent letters. Zielonka's asynchronous automata are a model of a distributed implementation of a regular trace language. It differs from realisability of MPSTs and HMSCs in several ways: first, processes in this model synchronise by rendez-vous (that may involve more than two processes), second, processes may exchange additional information during rendez-vous (not just the message label specified by the choreography), and third, the choreography is commutation-closed. As a consequence, all regular trace languages are implementable, but the projection operation is highly non-trivial in this setting. Although quite
far from MPSTs at first sight, some old works on Mazurkiewicz traces could possibly shed some light on a few questions that arise from the study of the complementability of global types~\cite{DGLP25}, and which, to the best of our knowledge, remain open, like the decidability of the complementability of a global type, or concise complementation procedures for non commutation-closed global types beyond sender-driven choices.

	\paragraph{AI disclosure.}
	The Rocq mechanisation of the results of this paper (see Appendix~\ref{app:mechanisation}) has been produced with the help of an AI assistant (Claude Code, by Anthropic), under the supervision of the authors. All proofs of the mechanisation are checked by the Rocq proof assistant, and the axioms it relies on are listed in Appendix~\ref{app:mechanisation}. Sections \ref{sec:decidability-bag} and \ref{sec:decidability-bounded} have also being written with the help of an AI assistant (Claude Code, by Anthropic), under the supervision of the authors. The authors have verified the correctness of all statements and proofs in this paper.

\bibliographystyle{alphaurl}

\bibliography{refs}

\appendix
\section{Correspondence with the Rocq Mechanisation}\label{app:mechanisation}

The results of Sections~\ref{sec:realisability} and~\ref{sec:decidability-of-realisability}, and the definitions and properties of communication models they rely on, are mechanised in the Rocq proof assistant, using the MathComp and RegLang libraries \cite{di_giusto_2026_24833786}.
Tables~\ref{tab:mechanisation-defs} and~\ref{tab:mechanisation} give, for each definition and result of the paper, the file and the name of the corresponding Rocq statement: Table~\ref{tab:mechanisation-defs} covers the preliminaries and global types (Sections~\ref{sec:preliminaries} and~\ref{sec:global_types}), and Table~\ref{tab:mechanisation} covers realisability and its decidability (Sections~\ref{sec:realisability} and~\ref{sec:decidability-of-realisability}).

\begin{table}[t]
\centering
\footnotesize
\begin{tabular}{p{0.33\textwidth}p{0.25\textwidth}p{0.33\textwidth}}
\hline
\textbf{Paper} & \textbf{File} & \textbf{Rocq name} \\
\hline
Def.~\ref{def:msc} (MSC) & \texttt{MSC.v} & \texttt{msc}, \texttt{msc\_of} \\
Def.~\ref{def:communication-model} & \texttt{CommModels.v} & \texttt{commodel} \\
Defs.~\ref{def:bag-communication-model}, \ref{def:p2p-communication-model}, \ref{def:causal-model} & \texttt{CommModels.v} & \texttt{bag}, \texttt{synch}, \texttt{p2p}, \texttt{causal} \\
Def.~\ref{def:linearisable-msc} & \texttt{CommModels.v} & \texttt{linearisable}, \texttt{msc\_set} \\
Def.~\ref{def:executions-of-cfsms} & \texttt{CFSM.v} & \texttt{ex\_sys}, \texttt{msc\_sys} \\
Defs.~\ref{def:orphan-free}, \ref{def:deadlock-free} & \texttt{CFSM.v} & \texttt{orphan\_free\_sys}, \texttt{deadlock\_free} \\
Lemma~\ref{lem:reformulation-of-ppmodel-def} & \texttt{ModelProperties.v} & \texttt{p2p\_reformulation} \\
Prop.~\ref{prop:pp-is-scheduler-invariant} & \texttt{CommModels.v} & \texttt{p2p\_msc}, \texttt{causal\_msc} \\
Def.~\ref{def:scheduler-insensitive-model} & \texttt{SchedulerInsensitive.v} & \texttt{sched\_insensitive} \\
Scheduler-invariant implies scheduler-insensitive & \texttt{SchedulerInsensitive.v} & \texttt{sched\_insensitive\_closed} \\
$\bagmodel$, $\ppmodel$, $\causalmodel$, $\synchmodel$ are scheduler-insensitive & \texttt{SchedulerInsensitive.v} & \texttt{bag\_sched\_insensitive}, \dots \\
Prop.~\ref{prop:bounded-scheduler-insensitive} ($k=1$) & \texttt{Bounded.v} & \texttt{p2p1\_sched\_insensitive} \\
Def.~\ref{def:sender-driven} & \texttt{GlobalTypes.v} & \texttt{sender\_driven} \\
Def.~\ref{def:global-type-language} & \texttt{GlobalTypes.v} & \texttt{exist\_lang}, \texttt{ex\_gt} \\
Prop.~\ref{prop:impact-of-comm-model-on-gt-semantics} & \texttt{ModelProperties.v} & \texttt{ex\_gt\_mono} \\
\hline
\end{tabular}
\caption{Correspondence between the definitions and results of Sections~\ref{sec:preliminaries} and~\ref{sec:global_types} and the Rocq mechanisation.}
\label{tab:mechanisation-defs}
\end{table}

\begin{table}[ht]
\centering
\footnotesize
\begin{tabular}{p{0.33\textwidth}p{0.25\textwidth}p{0.33\textwidth}}
\hline
\textbf{Paper} & \textbf{File} & \textbf{Rocq name} \\
\hline
Def.~\ref{def:projected-system} & \texttt{Projection.v} & \texttt{proj\_sys} \\
Prop.~\ref{prop:msc-synch-inclusion} & \texttt{Projection.v} & \texttt{univ\_exist\_synch} \\
Def.~\ref{def:realisability} & \texttt{Realisability.v} & \texttt{CC}, \texttt{realisable\_by}, \texttt{realisable} \\
Prop.~\ref{prop:msc-version-of-cond1-of-realizability} & \texttt{Realisability.v} & \texttt{CC\_msc} \\
Prop.~\ref{prop:monotonicity-of-cc} & \texttt{Monotonicity.v} & \texttt{CC\_mono} \\
Lemma~\ref{lem:df-as-msc-property} & \texttt{Realisability.v} & \texttt{realisable\_DF'} \\
Thm.~\ref{thm:monotonicity-of-deadlock-free-realisability} & \texttt{Monotonicity.v} & \texttt{realisable\_mono} \\
Cor.~\ref{cor:realisability-in-com-implies-realisability-in-synch} & \texttt{Realisability.v} & \texttt{realisable\_synch} \\
Cor.~\ref{cor:realisability-hierarchy} & \texttt{Monotonicity.v} & \texttt{realisable\_bag\_p2p}, \texttt{realisable\_p2p\_causal}, \texttt{realisable\_causal\_synch} \\
$\ppmodel$-realisability implies 1-bounded $\ppmodel$-realisability & \texttt{Bounded.v} & \texttt{realisable\_p2p\_p2p1} \\
\hline
Thm.~\ref{thm:main-theorem-realisability} & \texttt{Reduction.v} & \texttt{reduction\_to\_synch'} \\
Def.~\ref{def:rsc-execution} & \texttt{CommModels.v}, \linebreak[0]\texttt{RegSC.v} & \texttt{rsc}, \texttt{msc\_rsc} \\
Def.~\ref{def:regsc-set} & \texttt{RegSC.v} & \texttt{regsc\_ex\_by} \\
Lemma~\ref{lem:regularity-of-mscsofcfsms} & \texttt{RegSC.v} & \texttt{shuffle\_lang}, \texttt{sys\_regsc} \\
Lemma~\ref{lem:regularity-of-prefixclosure} & \texttt{Condition3.v} & \texttt{pref\_aut\_sys\_correct} \\
\quad Claim 1 & \texttt{BagConfig.v} & \texttt{bag\_pref\_config} \\
\quad Claim 3 & \texttt{Coverability.v} & \texttt{coverability\_basis} (axiom) \\
\quad The automaton & \texttt{BagAut.v} & \texttt{pref\_aut\_bag}, \texttt{pref\_aut\_bag\_correct} \\
Prop.~\ref{prop:decidability-of-implementability-in-synch} & \texttt{Condition4.v} & \texttt{complement}, \texttt{cond4\_decidable} \\
Lemma~\ref{lem:decidability-of-condition-3} & \texttt{Condition3.v} & \texttt{lemma\_4\_7\_bag} \\
Decidability of condition~1 (for $\bagmodel$) & \texttt{Decidability.v} & \texttt{cond1'\_decidable\_bag} \\
Decidability of condition~2 (for $\bagmodel$) & \texttt{Decidability.v} & \texttt{cond2\_decidable\_bag} \\
Thm.~\ref{thm:decidability-of-implementability-in-p2p} & \texttt{Decidability.v} & \texttt{realisability\_decidable\_bag} \\
Lemma~\ref{lem:bounded-executions-regular} & \texttt{Bounded.v} & \texttt{bounded1\_unique}, \texttt{p2p1\_bag1}, \texttt{bag1\_regular} \\
Lemma~\ref{lem:bounded-condition-2} & \texttt{DecidabilityBounded.v} & \texttt{cond2\_decidable\_p2p1} \\
Lemma~\ref{lem:bounded-condition-3} & \texttt{DecidabilityBounded.v} & \texttt{bag1\_ext}, \texttt{cond3\_deadlock\_free\_bag1}, \texttt{cond3\_decidable\_p2p1} \\
Lemma~\ref{lem:bounded-condition-1} & \texttt{DecidabilityBounded.v} & \texttt{cond1'\_decidable\_p2p1} \\
Thm.~\ref{thm:decidability-of-realisability-in-bounded} & \texttt{DecidabilityBounded.v} & \texttt{realisability\_decidable\_p2p1}, \texttt{realisability\_decidable\_bag1} \\
\hline
\end{tabular}
\caption{Correspondence between the results of Sections~\ref{sec:realisability} and~\ref{sec:decidability-of-realisability} and the Rocq mechanisation.}
\label{tab:mechanisation}
\end{table}

\paragraph{Differences with the paper statements.}
\begin{itemize}
    \item Proposition~\ref{prop:msc-version-of-cond1-of-realizability} is mechanised for the projected system $\cfsms=\projectionof{\gt}$, which is the case used in the paper; for an arbitrary system, the direction from (CC') to (CC) does not hold (for instance, for a system whose CFSMs have empty languages).
    \item In Lemma~\ref{lem:reformulation-of-ppmodel-def}, the order $\porderof{M}$ is the happens-before relation of $\mscof{e}$, transported to the positions of $e$ (\texttt{hbi}).
    \item Proposition~\ref{prop:monotonicity-of-cc} is mechanised without the hypothesis $\executionsofmodel{\synchmodel}\subseteq\executionsofmodel{\acommunicationmodel_1}$, which is not needed.
    \item Proposition~\ref{prop:pp-is-scheduler-invariant} is mechanised as the closure of $\ppmodel$ and $\causalmodel$ under linearisations of their MSCs ($\bagmodel$ contains all executions); Definition~\ref{def:scheduler-invariant-communication-model} itself is not stated.
    \item Theorem~\ref{thm:main-theorem-realisability} is also mechanised with the weaker condition $\mscsofcfsms{\projectionof{\gt}}{\acommunicationmodel}\subseteq\prefixclosureof{\mscsetofmodel{\synchmodel}}$ in place of condition~1 (\texttt{reduction\_to\_synch}); the standing assumption that global types are pruned is not needed.
    \item The bounded versions of $\ppmodel$ and $\bagmodel$ (Proposition~\ref{prop:bounded-scheduler-insensitive}, the end of Section~\ref{sec:monotonicity}, and Section~\ref{sec:decidability-bounded}) are mechanised for queues of size $1$ only.
    \item Proposition~\ref{prop:decidability-of-implementability-in-synch} is mechanised as the existence of a Boolean function \texttt{cond4b} deciding condition~4 for every global type and complement.
    \item The decidability of conditions~1 and~2 in $\bagmodel$, used but not proved in the proof of Theorem~\ref{thm:decidability-of-implementability-in-p2p}, is mechanised; condition~2 is decided for global types satisfying condition~1, as in Theorem~\ref{thm:main-theorem-realisability}.
\end{itemize}

\paragraph{Axioms.}
The mechanisation uses no axiom of the standard library (such as functional extensionality or excluded middle).
It uses the following axioms, which state results from the literature or claims that are not proved in Rocq.
\begin{enumerate}
    \item \texttt{coverability\_basis} (\texttt{Coverability.v}): the computability of a finite basis of the set of configurations of a vector addition system with states from which a set of control states is coverable~\cite{DBLP:conf/lics/AbdullaCJT96,DBLP:journals/tcs/FinkelS01}, stated in the following form: for every vector addition system with states with control states $Q$, counters indexed by $X$, and set of target control states $F$, one can compute $K\in\N$ and a test $g$ such that a configuration $(q,\mu)$ can reach a configuration with control state in $F$ if and only if $g(q,\lfloor\mu\rfloor_K)$ holds, where $\lfloor\mu\rfloor_K(x)=\min(\mu(x),K)$. This is Claim~3 in the proof of Lemma~\ref{lem:regularity-of-prefixclosure}.
    \item \texttt{mso\_formula}, \texttt{mso\_sat}, and \texttt{stw} (\texttt{MSO.v}): abstract parameters for MSO sentences over MSCs, their models, and the special tree-width of an MSC~\cite{DBLP:conf/concur/BolligGFLLS21,DBLP:journals/pacmpl/GiustoFLL23}.
    \item \texttt{synchronizability\_decidable} (\texttt{MSO.v}): for $\acommunicationmodel\in\{\bagmodel,\ppmodel,\causalmodel\}$ and an MSO-definable class $\mathcal{C}$ of MSCs of bounded special tree-width, it is decidable whether $\mscsofcfsms{\cfsms}{\acommunicationmodel}\subseteq\mathcal{C}$ for a system $\cfsms$~\cite[Theorem~6.3]{DBLP:journals/pacmpl/GiustoFLL23}, extending~\cite[Theorem~13]{DBLP:conf/concur/BolligGFLLS21}.
    \item \texttt{pref\_synch\_mso} (\texttt{MSO.v}): the set $\prefixclosureof{\mscsetofmodel{\synchmodel}}$ of prefixes of synchronous MSCs is MSO-definable. This claim is not stated in~\cite{DBLP:conf/concur/BolligGFLLS21,DBLP:journals/pacmpl/GiustoFLL23}; the proof idea is that $M$ is a prefix of a synchronous MSC if and only if the conflict graph of $M$~\cite{DBLP:conf/concur/BolligGFLLS21}, extended with an edge from every message involving $q$ to every unmatched send to $q$, is acyclic, which is MSO-expressible.
    \item \texttt{pref\_synch\_stw} (\texttt{MSO.v}): prefixes of synchronous MSCs have bounded special tree-width. This claim is not stated in~\cite{DBLP:conf/concur/BolligGFLLS21,DBLP:journals/pacmpl/GiustoFLL23}; the proof idea is that they are weakly 1-synchronous, and weakly $k$-synchronous MSCs have special tree-width at most $2k+\cardinalof{\Procs}$~\cite[Proposition~28]{DBLP:conf/concur/BolligGFLLS21}.
    \item \texttt{bounded\_mso\_decidable} (\texttt{DecidabilityBounded.v}): for an MSO sentence $\varphi$, it is decidable whether $\mscsofcfsms{\cfsms}{\ppmodel[1]}$ is included in the set of models of $\varphi$, for a system $\cfsms$. It follows from the regularity of the $1$-bounded linearisations of the MSCs satisfying an MSO sentence~\cite{DBLP:journals/iandc/GenestKM06,DBLP:journals/iandc/HenriksenMKST05}.
\end{enumerate}
Lemmas~\ref{lem:regularity-of-prefixclosure} and~\ref{lem:decidability-of-condition-3} depend on axiom~1 only; the decidability of condition~1 depends on axioms~2--5; Theorem~\ref{thm:decidability-of-implementability-in-p2p} depends on axioms~1--5; Lemma~\ref{lem:bounded-condition-1} and Theorem~\ref{thm:decidability-of-realisability-in-bounded} depend on axioms~2, 4 and~6.
All other mechanised results, including Theorems~\ref{thm:monotonicity-of-deadlock-free-realisability} and~\ref{thm:main-theorem-realisability}, Proposition~\ref{prop:decidability-of-implementability-in-synch}, the decidability of condition~2, and Lemmas~\ref{lem:bounded-executions-regular}--\ref{lem:bounded-condition-3}, are proved without axioms.

%



\end{document}